\documentclass[twocolumn,amsthm]{autart}

\usepackage{cite}
\usepackage{amsmath}
\usepackage{amssymb}
\usepackage{amsfonts}
\usepackage{mathtools}
\usepackage{mathrsfs}
\usepackage{bm}
\usepackage{graphicx}
\usepackage[ruled,vlined,norelsize,algo2e]{algorithm2e}
\usepackage{booktabs,multirow,array}
\usepackage{verbatim}
\usepackage[hyphens]{url}
\usepackage{enumitem}
\usepackage{wrapfig}
\usepackage{tikz}
\usetikzlibrary{arrows.meta,calc,backgrounds}
\usepackage{color}
\definecolor{wenqi}{rgb}{1,0,0}

\makeatletter

\let\c@lem\relax

\let\c@prop\relax

\let\c@assum\relax

\let\c@cor\relax

\let\c@defn\relax

\let\c@rem\relax

\let\c@prob\relax

\makeatother
\theoremstyle{plain}
\newtheorem{lem}{Lemma}
\newtheorem{prop}{Proposition}
\newtheorem{assum}{Assumption}
\newtheorem{cor}{Corollary}
\newtheorem{defn}{Definition}
\newtheorem{rem}{Remark}
\newtheorem{prob}{Problem}

\renewenvironment{pf}
  {\begin{proof}}
  {\end{proof}}

\usepackage{xstring}

\newcommand{\cref}[1]{%
  \IfBeginWith{#1}{ass:}{Assumption~\ref{#1}}{%
  \IfBeginWith{#1}{lem:}{Lemma~\ref{#1}}{%
  \IfBeginWith{#1}{thm:}{Theorem~\ref{#1}}{%
  \IfBeginWith{#1}{prop:}{Proposition~\ref{#1}}{%
  \IfBeginWith{#1}{eq:}{\eqref{#1}}{%
  \IfBeginWith{#1}{fig:}{Fig.~\ref{#1}}{%
  \IfBeginWith{#1}{sec:}{Section~\ref{#1}}{%
  \IfBeginWith{#1}{alg:}{Algorithm~\ref{#1}}{%
  \IfBeginWith{#1}{def:}{Definition~\ref{#1}}{%
  \IfBeginWith{#1}{prob:}{Problem~\ref{#1}}{%
  \IfBeginWith{#1}{rem:}{Remark~\ref{#1}}{%
  \IfBeginWith{#1}{tab:}{Table~\ref{#1}}{%
  \IfBeginWith{#1}{app:}{Appendix~\ref{#1}}{%
  \ref{#1}%
  }}}}}}}}}}}}}%
}

\newcommand{\R}{\mathbb{R}}
\newcommand{\N}{\mathbb{N}}

\newcommand{\col}{\operatorname{col}}
\newcommand{\diag}{\operatorname{diag}}
\newcommand{\rank}{\operatorname{rank}}
\newcommand{\Ker}{\operatorname{ker}}
\newcommand{\argmin}{\operatorname*{arg\,min}}
\newcommand{\trans}{^{\mathsf T}}
\newcommand{\norm}[1]{\left\lVert #1\right\rVert}
\newcommand{\abs}[1]{\left\lvert #1\right\rvert}

\newcommand{\set}[1]{\left\{#1\right\}}

\newcommand{\cI}{\mathcal{I}}
\newcommand{\cA}{\mathcal{A}}
\newcommand{\cE}{\mathcal{E}}
\newcommand{\cU}{\mathcal{U}}
\newcommand{\cW}{\mathcal{W}}
\newcommand{\cZ}{\mathcal{Z}}
\newcommand{\cD}{\mathcal{D}}
\newcommand{\cB}{\mathcal{B}}

\newcommand{\full}{\mathrm{F}}
\newcommand{\SR}{\mathrm{SR}}

\begin{document}
\begin{frontmatter}
\runtitle{Decision-Sufficient History Attention for Model Predictive Control}
\title{Decision-Sufficient History Attention for\\Model Predictive Control\thanksref{footnoteinfo}} 
\thanks[footnoteinfo]{This work was supported in part by: a) NSF under grant Nos. SLES-2415479, b) NASA ULI under grant No. 80NSSC25M7104, c) ARO under grant No. W911NF-24-1-0174, and d) the NYUAD Center for AI and Robotics, funded by Tamkeen under the NYUAD Research Institute Award CG010.}
\author[NYUAD]{Wenqi Cai}\ead{wenqi.cai@nyu.edu},
\author[KU]{Muhammad Bakr Abdelghany}\ead{muhammad.babdelghany@ku.ac.ae},
\author[Linkoping]{Kai Wang}\ead{kai.wang@liu.se},
\author[GeorgiaTech]{Kyriakos G. Vamvoudakis}\ead{kyriakos@gatech.edu},
\author[NTNU]{Sebastien Gros}\ead{sebastien.gros@ntnu.no},
\author[NYUAD]{Anthony Tzes}\ead{anthony.tzes@nyu.edu}

\address[NYUAD]{Electrical Engineering Program, New York University Abu Dhabi, Abu Dhabi 129188, UAE}          
\address[KU]{Electrical Engineering, Khalifa University, Abu Dhabi 127788, UAE}
\address[Linkoping]{Division of Automatic Control, Department of Electrical Engineering, Link\"oping University, Link\"oping SE-581 83, Sweden} 
\address[GeorgiaTech]{School of Aerospace Engineering, Georgia Institute of Technology, Atlanta, GA 30332 USA}
\address[NTNU]{Department of Engineering Cybernetics, Norwegian University of Science and Technology, Trondheim 7034, Norway}
          

\begin{abstract}                          
Real-time budgets limit how much history controllers can process, yet data that improve an estimate need not significantly change the current control decision. This paper develops decision-sufficient history attention for model predictive control (MPC) to determine what history to retrieve and how much is sufficient. The construction gives attention a concrete query--key--value interpretation: local MPC sensitivities define query directions, cache-derived factor influences provide keys, and the original nonlinear factors with their raw data serve as values. Matching queries with keys ranks the historical factors to selectively retrieve their raw values. This yields a deterministic omission certificate for how much the MPC decision could change if the omitted history were restored. Under verifiable conditions, a passing certificate preserves the active set and preferred solution branch, and bounds the first-input deviation from the full-history input on that branch. If the certificate fails, a certify--expand algorithm increases the query rank or retrieves more factors. A convex benchmark corroborates the theoretical guarantees, whereas a nonlinear vessel study demonstrates that the method matches the full-history closed-loop cost while retrieving substantially fewer historical factors and reducing computation time.
\end{abstract}

\end{frontmatter}

\setlength{\parindent}{1em}
\section{Introduction}
\label{sec:introduction}
\par Model predictive control (MPC) with unknown system parameters often relies on evidence scattered across a long observation record, such as rare maneuvers that excite poorly known parameters, separated by long intervals carrying little information. Each stored data block contributes one nonlinear factor to the objective of a parameter estimator, and the resulting system parameter estimate conditions the MPC. Re-evaluating every factor at each step causes the estimation cost to grow with the record length~\cite{rao2003mhe}. A sliding window bounds this cost by retaining only the most recent observations and summarizing earlier data through an approximate arrival cost~\cite{alessandri2008mhe}, yet approximating this summary may still obscure old yet decisive evidence. This calls for a selection rule: \emph{which historical data does the controller need at the current step?}

\par Estimator-side accuracy alone cannot provide such a rule, since \emph{a small estimation error does not imply a small error in the control decision}~\cite{elmachtoub2022smart,lee2026pear}. A small estimation error can cause a large decision deviation and, conversely, a large estimation error may be harmless if it lies in a direction to which the current MPC move is insensitive. Hence, the relevance of a historical factor should be measured by its effect on the control decision, which requires tracing that effect through both the estimator and the constrained MPC solution.

\par Existing methods manage long histories primarily on the estimation side. Moving-horizon estimation (MHE) processes a finite window and summarizes earlier information through an arrival cost~\cite{rao2003mhe,schiller2026nonlinear,alessandri2025robust}, after which older data can no longer be re-evaluated in their original nonlinear form. In recursive estimators, forgetting has been introduced to discount older information without storing it~\cite{kulhavy1993forgetting}. The incremental factor-graph method in~\cite{kaess2012isam2} exploits sparsity and selective relinearization, but when every factor depends on the same parameter vector, each relinearization of that vector re-evaluates all factors. Moreover, value-directed belief compression and approximate information states have been proposed to construct compact statistics of the history that retain the information relevant to future decisions~\cite{subramanian2022ais,dave2024ais}, yet they still commit to a compressed representation ahead of time. On the control side, adaptive MPC and dual MPC schemes update parameter estimates or uncertainty sets recursively from incoming measurements~\cite{lorenzen2019robust,heirung2017dual}, rather than revisiting distant raw episodes when current data are uninformative. Consequently, existing methods face a structural trade-off: they either fold older observations forward into approximate summaries or running states before future control needs are known---thereby losing exact access to distant nonlinear evidence---or retain raw factors only at full-history cost. What remains missing is a mechanism allowing the current MPC step to retrospectively retrieve specific stored data blocks decisive for its present action, preserving exact nonlinear fidelity without evaluating the entire archive.

\par Regarding data selection in predictive control, the samples closest to the current open-loop trajectory have been retained in~\cite{naf2025choose}, while those closest to the current state and reference have been selected in~\cite{beerwerth2025less}. In data-enabled predictive control, columns of the trajectory Hankel matrix have been scored by a learned model of their closed-loop benefit in~\cite{li2025datamodel}, and corrupted columns have been excluded in~\cite{li2025rds} through influence-function sensitivities of the optimization solution. In~\cite{tzachristas2025topk}, certified omission has been developed for attention operators by bounding the output error of retaining only the top-$k$ weights. Similarly, constraints identified as inactive have been removed online from the MPC problem~\cite{jost2015online,nouwens2023constraintadaptive}, while dual certificates have been used in~\cite{kim2026shield} to discard its constraints and decision variables. However, these selection rules do not bound the resulting change in the MPC decision, and existing certificates apply to an attention operator or the MPC problem itself rather than serving as omission certificates for the stored data that determine an estimate.

\par Tracing how perturbations to an estimate propagate through a constrained controller builds on strong regularity and parametric optimization, which characterize how primal--dual solutions vary locally with problem data~\cite{bonnans2000perturbation,subotic2022sensitivity}. In linear-quadratic MPC, this dependence has been given a geometric description through critical regions with fixed active sets and affine control laws~\cite{bemporad2002explicit,tondel2003algorithm}. An advanced-step nonlinear MPC has been developed in~\cite{zavala2009advanced} to reduce the online computation by means of these sensitivities. Moreover, differentiable optimization has made solution sensitivities available to learning~\cite{amos2017optnet,amos2018differentiable}, and MPC-based reinforcement learning (MPC-RL) has used them to learn the parameters of the MPC scheme~\cite{gros2020datadriven,cai2026cost}. Attention-based models have also been integrated into MPC to supply learned costs and predictors~\cite{xiao2023performermpc,chen2026transformerencoder,marino2026stac} or solver initializations~\cite{celestini2024transformermpc,zinage2024transformermpc}. These works either use MPC sensitivities for online computation or learning, or feed information from learned attention models into MPC. However, the reverse flow---using MPC sensitivities to direct attention from the controller decision to the stored data of its estimator---remains largely unexplored.

\par To the best of our knowledge, no existing method uses the sensitivities of a constrained MPC to select stored estimator factors while certifying how omitting the remaining historical factors could change the MPC solution. To bridge this gap, this paper develops a decision-sufficient history attention framework, guided by a simple principle: \emph{MPC asks the history a control question}. Rather than asking which past factors best determine the parameter
estimate, it asks which factors can significantly change the current control decision. The framework casts history selection as a hard, unlearned form of query--key--value attention~\cite{vaswani2017attention} whose roles are fixed deterministically by the control problem. Specifically, a \emph{query} is a leading singular vector of a normalized estimate-to-decision operator capturing the parameter directions to which the current MPC decision is most sensitive; a \emph{key} is a factor's influence on the parameter estimate, computed from gradient and curvature quantities cached when that data block was last loaded; and a \emph{value} is the original nonlinear factor with its raw data. Matching the queries against the cache-derived keys ranks the historical factors before the corresponding raw blocks are loaded; this interaction defines the \emph{MPC-induced attention geometry}. The goal is \emph{decision sufficiency}: retrieving enough history so that restoring the omitted factors preserves both the active set and the preferred solution branch of the MPC (a property we term \emph{decision-cell preservation}) while keeping the first-input deviation within a prescribed tolerance. An omission certificate then bounds the effect of the omitted historical factors on the MPC decision, providing a theoretical guarantee for when the selected history is sufficient.


\begin{figure*}[t]
\centering
\begin{tikzpicture}[
  >={Stealth[length=1.7mm,width=1.3mm]},
  font=\footnotesize,
  blk/.style={draw=black, line width=0.6pt, fill=white, minimum height=9mm, align=center, inner sep=2pt, inner xsep=4pt},
  qkv/.style={line width=1.2pt, minimum width=24.5mm, minimum height=11mm, align=center, inner sep=1.5pt, inner xsep=3pt, rounded corners=1.5pt},
  op/.style={draw=black!80, line width=0.6pt, fill=white, minimum height=8mm, align=center, inner sep=1.5pt, rounded corners=1.5pt},
  aux/.style={draw=black!45, line width=0.5pt, fill=white, minimum height=7mm, align=center, inner sep=1.5pt, text=black!65, font=\scriptsize},
  sig/.style={->, line width=0.6pt},
  lbl/.style={font=\scriptsize, inner sep=1pt},
]
\definecolor{qc}{RGB}{31,90,180}
\definecolor{kc}{RGB}{0,150,100}
\definecolor{vc}{RGB}{204,121,167}
\definecolor{certc}{RGB}{196,106,18}

\begin{scope}[on background layer]
  \fill[black!3, draw=black!70, line width=0.8pt, rounded corners=3pt] (2.60,2.15) rectangle (9.72,6.55);
\end{scope}
\node[anchor=north east, font=\footnotesize\bfseries] at (9.64,6.50) {MPC-induced attention};

\node[qkv, draw=qc, fill=qc!10] (Q) at (3.98,5.45) {{\small\bfseries Query} $Q^-_{t,r}$\\[-1pt] {\scriptsize decision-sensitive}\\[-2pt] {\scriptsize directions}};
\node[qkv, draw=kc, fill=kc!10] (K) at (3.98,4.18) {{\small\bfseries Key} $\widetilde{\xi}^-_{t,j}$\\[-1pt] {\scriptsize cache-derived}\\[-2pt] {\scriptsize factor influence}};
\node[qkv, draw=vc, fill=vc!12] (V) at (3.98,2.90) {{\small\bfseries Value} $\phi_{t,j}$\\[-1pt] {\scriptsize raw nonlinear}\\[-2pt] {\scriptsize factors}};

\node[op, minimum width=17mm, minimum height=17mm] (S) at (6.40,4.82) {Q-K score\\[1pt] $\|{\color{qc}Q^-_{t,r}}{\color{kc!80!black}\widetilde{\xi}^-_{t,j}}\|_2$};
\node[op, minimum width=17mm] (T) at (8.55,4.82) {top-$k$\\[-1pt] selection};
\node[op, minimum width=17mm] (G) at (8.55,2.90) {retrieve\\[-1pt] selected blocks\\[-1pt] $j\in\mathcal{I}_t$};

\draw[sig, qc, line width=0.9pt] (Q.east) -- (S.west |- Q.east);
\draw[sig, kc, line width=0.9pt] (K.east) -- (S.west |- K.east);
\draw[sig] (S.east) -- (T.west);
\draw[sig] (T.south) -- (G.north);
\draw[sig, vc, line width=0.9pt] (V.east) -- (G.west);

\node[blk, minimum width=17mm] (P) at (0.85,2.90) {Plant\\[-1pt] {\scriptsize (unknown}\\[-2pt] {\scriptsize parameter $\eta^\circ$)}};
\node[blk, minimum width=20mm] (E) at (11.25,2.90) {Selected-factor\\[-1pt] estimator};
\node[blk, minimum width=12mm] (M) at (14.14,2.90) {MPC};
\node[blk, draw=certc!90!black, fill=certc!6, line width=0.9pt, minimum width=29mm] (C) at (14.35,0.85) {Omission certificate\\[-1pt] {\scriptsize (decision-sufficiency test)}};
\node[aux, minimum width=13mm] (L) at (16.82,2.90) {Robust\\[-1pt] release test};

\draw[line width=0.6pt, fill=black!3] (2.20,0.40) rectangle (7.30,1.40);
\foreach \j/\s in {1/0,2/0,3/1,4/1,5/0,6/0,7/0,8/0,9/0,10/0,11/0,12/0,13/1,14/0,15/0} {
  \pgfmathsetmacro{\x}{2.43+(\j-1)*0.335}
  \ifnum\s=1 \fill[vc] (\x-0.12,0.55) rectangle (\x+0.12,1.07);
  \else \fill[black!20] (\x-0.12,0.55) rectangle (\x+0.12,1.07); \fi
  \fill[kc!45] (\x-0.12,1.10) rectangle (\x+0.12,1.22);
}
\node[lbl, anchor=north west, text=black!75] at (2.20,0.36) {factor store: data blocks $\tau_{t,j}$ and caches};

\draw[sig] (L.north) |- (0.85,7.45) -- (P.north);
\node[lbl, above] at (15.20,7.45) {$u_t$};
\coordinate (bk) at (L.north |- 0,4.45);
\fill (bk) circle (1.1pt);
\draw[sig] ($(bk)+(-0.40,0)$) node[lbl, left, align=right, text=black!65] {fail/timeout:\\ backup} -- (bk);
\draw[sig] ($(P.east)+(0,0.20)$) -- (2.06,3.10) |- (M.north |- 0,7.10) -- (M.north);
\node[lbl, above] at (3.20,7.10) {$x_t$};
\draw[sig] (P.south) |- (2.20,0.90);
\node[lbl, anchor=north west, align=left, font=\fontsize{7}{8}\selectfont,] at (0.92,2.12) {new data};
\draw[sig, qc, dashed, line width=0.8pt] ($(M.north west)+(0.20,0)$) -- node[lbl, pos=0.45, left, align=right, text=qc, font=\fontsize{7}{8}\selectfont,] {sensitivity of\\ previous MPC solution} ($(M.north west)+(0.20,3.35)$) -| (Q.north);
\draw[sig, kc, line width=0.8pt] (2.40,1.40) |- (K.west);
\node[lbl, anchor=west, text=kc!75!black] at (2.43,1.78) {cache};
\draw[sig, vc, line width=0.8pt] (3.98,1.40) -- node[lbl, pos=0.45, right, text=vc!65!black, font=\fontsize{7}{8}\selectfont,] {raw block, loaded only if selected} (V.south);
\draw[sig] (E.east) -- node[lbl, above=2pt, font=\tiny,] {estimate} node[lbl, below=1pt, font=\tiny,] {$\widehat{\eta}_t^{\mathcal{I}}$} (M.west);
\draw[sig] (M.east) -- node[lbl, above=2pt, font=\tiny,] {candidate} node[lbl, below=1pt, font=\tiny,] {$z_t^{\mathrm c}$} (L.west);
\draw[sig, qc, line width=0.8pt] (M.south) -- node[lbl, pos=0.40, right, align=left, text=qc, font=\tiny,] {posterior\\ queries $Q_{t,r}$} (M.south |- C.north);
\draw[sig] ($(E.south east)+(-0.25,0)$) |- ($(C.west)+(0,0.22)$);
\node[lbl, anchor=west, align=left, font=\tiny,] at ($(E.south east)+(-0.20,-0.45)$) {displacement\\ bound $\bar{e}_{\eta,t}$};
\draw[sig, kc, line width=0.8pt] (7.30,0.62) -- (7.60,0.62) -- (7.60,-0.02) -- node[lbl, pos=0.03, anchor=south west, text=kc!75!black, font=\tiny,] {keys of omitted factors $\widetilde{\xi}_{t,j}$, $j\notin\mathcal{I}_t$} (C.south |- 0,-0.02) -- (C.south);
\draw[sig, certc!90!black, line width=0.6pt] (C.east) -| node[lbl, pos=0.25, above, text=certc!90!black,font=\fontsize{6}{7}\selectfont,] {\textbf{pass}} (L.south);
\draw[sig, certc!90!black, dashed, line width=0.7pt] ($(C.west)+(0,-0.15)$) -| node[lbl, pos=0.62, right, align=left, text=certc!90!black, font=\fontsize{6}{7}\selectfont,] {\textbf{fail}: increase query\\ rank $r$ or factors $k$} (8.85,2.15);
\draw[sig, vc, line width=1.1pt] (G.east) -- (E.west);
\end{tikzpicture}
\caption{Closed-loop architecture of decision-sufficient history attention. MPC sensitivities form the queries $Q^-_{t,r}$, cache-derived factor influences the keys $\widetilde{\xi}^-_{t,j}$, and the raw nonlinear factors the values $\phi_{t,j}$, so that only the top-scoring set $\mathcal{I}_t$ is loaded into the selected-factor estimator. The omission certificate, evaluated on the omitted keys, decides whether the selection suffices.}
\label{fig:architecture}
\end{figure*}
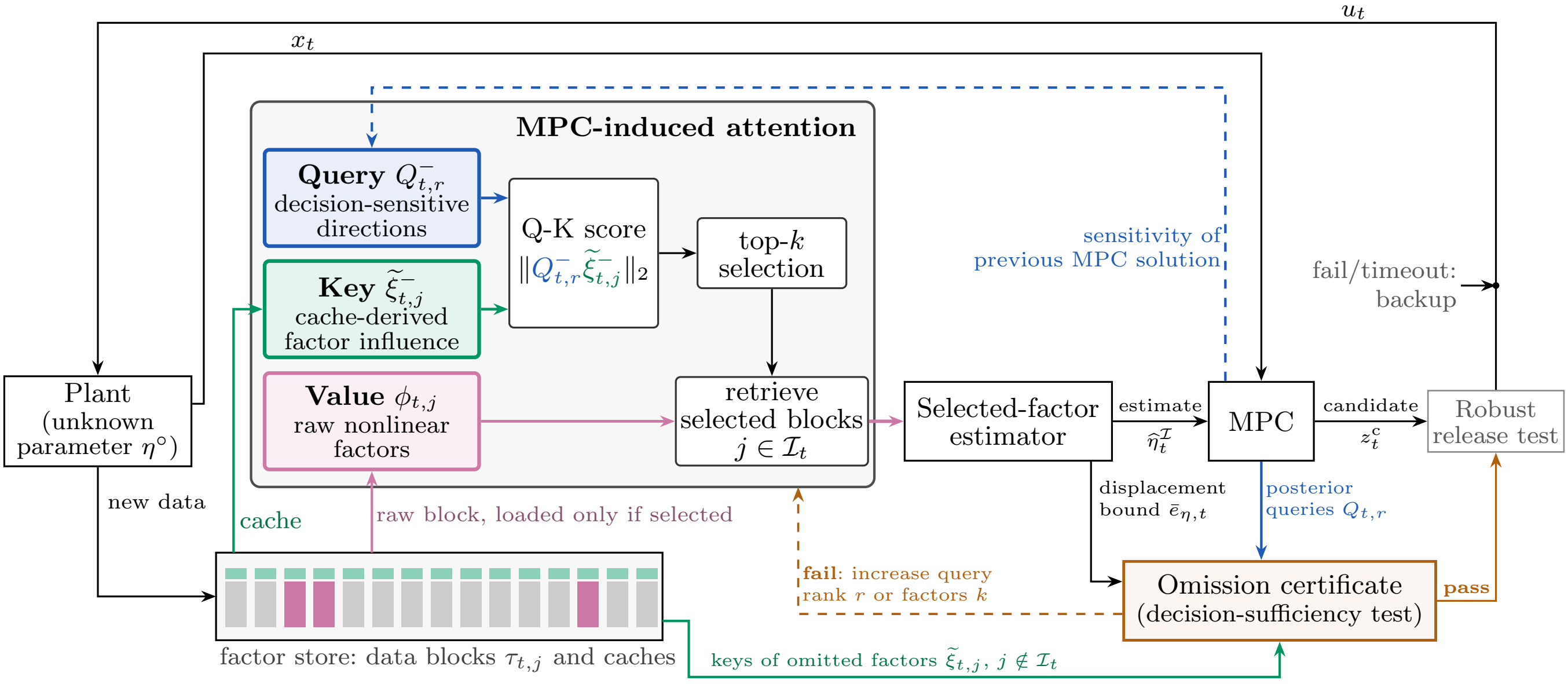

\par Fig.~\ref{fig:architecture} summarizes the complete online framework. Scoring the cache-derived keys against the MPC-induced queries determines which values are retrieved for the selected-factor estimator and MPC. If the omission certificate fails, the procedure increases the query rank or retrieves additional factors and retries. A certified candidate must also pass a separate robust release test to ensure safe execution; if no candidate is released before the deadline, the controller applies a backup input. The main contributions of this paper are as follows:

\begin{enumerate}[label=\roman*), leftmargin=*]
\item We construct an \emph{MPC-induced attention geometry} that combines estimator curvature with normalized MPC sensitivities to rank historical factors by their local impact on the first input and decision margins. For a fixed query rank, the resulting subspace retains the most decision-sensitive directions and minimizes the worst-case first-order decision effect discarded by the queries.

\item A deterministic \emph{omission certificate} is derived to verify when unselected historical factors can be omitted without significantly changing the current MPC decision. Under the stated regularity and error-bound conditions, a passing certificate guarantees decision-cell preservation and bounds the first-input deviation from the full-history input along the selected MPC solution branch.

\item For practical online deployment, we develop an adaptive \emph{certify--expand attention algorithm} that uses the omission certificate as a stopping rule for retrieval. If certification fails, the algorithm increases the query rank or retrieves additional factors, subject to the available computation time.

\end{enumerate}

Two complementary numerical studies evaluate the proposed framework. A convex benchmark verifies the theoretical guarantees via analytical bounds, while a nonlinear autonomous surface vessel (ASV) study demonstrates that the online procedure closely matches the full-history closed-loop performance with substantially less computation time as the history grows. Finally, as an extra computational benefit, the selected-branch Karush--Kuhn--Tucker (KKT) factorization used to construct the attention queries can be reused through additional back-substitutions to compute the policy sensitivities with respect to the MPC parameters required in MPC-RL.

\par The rest of the paper is organized as follows. Section~\ref{sec:problem_formulation} formulates the problem. Sections~\ref{sec:geometry} and~\ref{sec:omission} form the theoretical core: the former constructs the MPC-induced attention geometry, while the latter derives the omission certificate and decision-cell preservation guarantees. Section~\ref{sec:attention} presents the online algorithm, and Section~\ref{sec:mpcrl} discusses shared-KKT reuse for MPC-RL. Sections~\ref{sec:experiments} and~\ref{sec:conclusion} present the numerical results and concluding remarks.

\emph{Notation.} For vectors $a_1,\ldots,a_m$,
$\col(a_1,\ldots,a_m)$ denotes their vertical concatenation, while $\diag(\cdot)$ and $\operatorname{blkdiag}(\cdot)$ form diagonal and block-diagonal matrices, respectively. For symmetric matrices, $\succeq$ and $\succ$ denote the positive-semidefinite and positive-definite orders, and inequalities between vectors, including $\succ$, hold componentwise. The sets $\mathbb{N}$ and $\mathbb{R}_{\geq0}$ contain the natural and the nonnegative real numbers, $I$ is the identity matrix, $\lambda_{\min}(\cdot)$ is the smallest eigenvalue of a symmetric matrix, and $\operatorname{int}(\cdot)$ is the interior of a set. The Jacobian of $F$ with respect to $x$ is denoted by $D_xF$, and $\norm{\cdot}_2$ denotes the Euclidean norm for vectors and the induced spectral norm for matrices. For $M\succ0$, the weighted norm is $\norm{a}_M:=\sqrt{a\trans Ma}$, and its dual norm is $\norm{a}_{M^{-1}}$.
\section{Problem Formulation}
\label{sec:problem_formulation}

\subsection{System dynamics and parameter estimation}

\par Consider the discrete-time plant
\begin{equation}
 x_{t+1}=f_{\rm p}(x_t,u_t,\eta^\circ,w_t),\qquad
 y_t=h_{\rm p}(x_t,\eta^\circ,v_t),
 \label{eq:plant}
\end{equation}
where $t\in\N$, $x_t\in\R^{n_x}$ is the state, $u_t\in\cU\subset\R^{n_u}$ is the control input, $y_t\in\R^{n_y}$ is an auxiliary observation, and $w_t\in\cW$ and $v_t\in\mathcal V$ are bounded process and measurement disturbances, respectively. The constant vector $\eta^\circ\in\cZ\subset\R^{n_\eta}$ collects unknown system parameters such as damping coefficients, current velocities, or actuator gains. The controller receives a possibly noisy measurement of the current state and uses the stored historical data to estimate $\eta^\circ$.

\par Let $\mathcal H_t:=\mathcal H_{\rm pre}\cup\{(x_k^{\rm m},u_k,y_k)\}_{k=0}^{t-1}\cup\{(x_t^{\rm m},y_t)\}$ denote the data record available before $u_t$ is chosen, where $\mathcal H_{\rm pre}$ contains data collected before operation and $x_k^{\rm m}$ denotes the available state measurement, with $x_k^{\rm m}=x_k$ in the exact-measurement case. The record is partitioned into non-overlapping blocks $\tau_{t,j}$, $j\in\mathcal J_t:=\set{1,\ldots,L_t}$, each of which may span several sampling instants. Each block defines a factor $\phi_{t,j}:\cZ\to\R_{\geq0}$ measuring the mismatch between its available measurements and the predictions of \eqref{eq:plant} under a candidate parameter value $\eta\in\cZ$. The arrival term $\phi_{t,0}$ represents prior information and may summarize data that are no longer stored. Using all stored factors gives the full-history estimate, whereas a selected set $\cI\subseteq\mathcal J_t$ gives the selected-factor estimate
\begin{subequations}
\label{eq:estimators}
\begin{align}
 \Phi_t^\full(\eta)&:=\phi_{t,0}(\eta)+\sum_{j\in\mathcal J_t}\phi_{t,j}(\eta),\quad
 \eta_t^\full\in\argmin_{\eta\in\cZ}\Phi_t^\full(\eta),
 \label{eq:full_estimator}\\
 \Phi_t^\cI(\eta)&:=\phi_{t,0}(\eta)+\sum_{j\in\cI}\phi_{t,j}(\eta),\quad
 \widehat\eta_t^\cI\approx\argmin_{\eta\in\cZ}\Phi_t^\cI(\eta).
 \label{eq:reduced_estimator}
\end{align}
\end{subequations}
Each selected factor keeps its original data and weights, and $\approx$ denotes an inexact solve subject to a prescribed stationarity tolerance. The factors in $\cI$ are \emph{retrieved} by loading their raw blocks to form \eqref{eq:reduced_estimator}; the omitted blocks $\set{\tau_{t,j}}_{j\notin\cI}$ remain stored but are not loaded. Throughout, a hat (~$\widehat{\cdot}$~) indicates quantities derived from the selected-factor solve.

\par To assess the effect of history selection, we compare $\widehat\eta_t^\cI$ with $\eta_t^\full$. Their \emph{selected-to-full displacement} $\eta_t^\full-\widehat\eta_t^\cI$ is measured in a metric $M_{\eta,t}\in\R^{n_\eta\times n_\eta}$, $M_{\eta,t}\succ0$, that accounts for the units and relative scales of the parameter coordinates and is fixed during sampling instant $t$. For a trial radius $R\geq0$, define the metric ball
\begin{equation}
  \cB_t(\widehat\eta_t^\cI,R):=
  \set{\eta\in\cZ:
  \norm{\eta-\widehat\eta_t^\cI}_{M_{\eta,t}}\leq R}.
  \label{eq:metric_ball}
\end{equation}
The following conditions allow the selected-to-full displacement to be bounded locally.

\begin{assum}[Estimator regularity]
\label{ass:estimator}
The set $\cZ$ is convex, and the factors $\phi_{t,j}$,
$j\in\{0\}\cup\mathcal J_t$, are twice continuously
differentiable on an open set containing $\cZ$.
The full-history objective $\Phi_t^\full$ is convex on $\cZ$
and admits a minimizer
$\eta_t^\full\in\operatorname{int}(\cZ)$. For a radius $R\geq0$, there exists a computable
curvature lower bound $\mu_t>0$ such that
\begin{equation}
\nabla^2\Phi_t^\full(\eta)\succeq\mu_tM_{\eta,t},
 \qquad
 \forall\eta\in\cB_t(\widehat\eta_t^\cI,R).
 \label{eq:full_strong_convexity}
\end{equation}
The solver for the selected-factor problem~\eqref{eq:reduced_estimator}
returns
$\widehat\eta_t^\cI\in\operatorname{int}(\cZ)$ satisfying
\begin{equation}
 \norm{\nabla\Phi_t^\cI(\widehat\eta_t^\cI)}_{M_{\eta,t}^{-1}}
 \leq\varepsilon_{{\rm opt},t},
 \label{eq:estimator_tolerance}
\end{equation}
where $\varepsilon_{{\rm opt},t}\geq0$ is a known stationarity
tolerance.
\end{assum}
\noindent The curvature condition~\eqref{eq:full_strong_convexity} is used to convert the weighted full-history gradient norm at $\widehat\eta_t^\cI$ into a bound on the displacement $\eta_t^\full-\widehat\eta_t^\cI$, while \eqref{eq:estimator_tolerance} allows the selected-factor problem to be solved inexactly.
\subsection{MPC and decision cells}
\par At sampling instant $t$, let $\chi_t\in\R^{n_\chi}$ denote the known MPC context vector collecting the current state measurement and reference signals, e.g., $\chi_t=\col(x_t^{\rm m},r_t^{\rm ref})$. Let $\theta_t\in\Theta\subset\R^{n_\theta}$ denote the known, tunable MPC-parameter vector (e.g., cost weights), which is either fixed by design or updated by an outer loop such as MPC-RL. With $\chi_t$ and $\theta_t$ known and held fixed, the MPC solves the following problem at the parameter estimate $\eta$ supplied by the estimator:
\begin{equation}
\begin{aligned}
 \min_{z\in\R^{n_z}}\ &\ell_{\theta_t}(z;\chi_t,\eta)\\
 \mathrm{s.t.}\ &h(z;\chi_t,\eta)=0,\quad g(z;\chi_t,\eta)\preceq0,
\end{aligned}
\label{eq:branch_mpc}
\end{equation}
where $z$ stacks the predicted state and input trajectories, $\ell_{\theta_t}$ is the cost, $h$ collects the equality constraints, and $g\in\R^{n_g}$ collects the inequality constraints.

\par A nonconvex MPC may have several local solutions. Let the finite set $\cE$ index the solution branches represented by the solver. Each \emph{branch} $e\in\cE$ tracks a local optimizer $z_{\theta_t,e}^\star(\chi_t,\eta)$ of \eqref{eq:branch_mpc} as $\eta$ varies, with branch value $J_{\theta_t,e}^\star(\chi_t,\eta):=\ell_{\theta_t}(z_{\theta_t,e}^\star(\chi_t,\eta);\chi_t,\eta)$. With $S_u\in\R^{n_u\times n_z}$ extracting the first input and a fixed tie-breaking rule, the lowest-cost represented branch and the MPC policy are
\begin{equation}
\begin{aligned}
 e_{\theta_t}^\star(\chi_t,\eta)
 &\in\argmin_{e\in\cE}J_{\theta_t,e}^\star(\chi_t,\eta),\\
 \pi_{\theta_t}(\chi_t,\eta)
 &:=S_u z_{\theta_t,e_{\theta_t}^\star(\chi_t,\eta)}^\star(\chi_t,\eta).
\end{aligned}
\label{eq:mpc_policy}
\end{equation}
Evaluating this policy at the two estimates gives the full-history and selected-factor inputs
\begin{equation}
 u_t^\full:=\pi_{\theta_t}(\chi_t,\eta_t^\full),\qquad
 \widehat u_t^\cI:=\pi_{\theta_t}(\chi_t,\widehat\eta_t^\cI),
 \label{eq:mpc_inputs}
\end{equation}
which use the same $\chi_t$ and $\theta_t$ and differ only through the parameter estimate.

\par To trace this difference through the MPC, fix the branch $e:=e_{\theta_t}^\star(\chi_t,\widehat\eta_t^\cI)$ selected at $\widehat\eta_t^\cI$ and its active inequality set $\cA\subseteq\set{1,\ldots,n_g}$. The set $\cE_t^{\rm cmp}\subseteq\cE\setminus\set{e}$ contains the represented branches considered for comparison. The KKT system for the selected branch $e$ is
\begin{equation}
 \omega:=\col(z,\lambda,\lambda_\cA^{\rm g}),\qquad F_{e,\cA}(\omega;\theta_t,\chi_t,\eta)=0,
 \label{eq:mpc_kkt}
\end{equation}
where $\lambda$ and $\lambda_\cA^{\rm g}$ are the equality and active-inequality multipliers, and $F_{e,\cA}$ stacks Lagrangian stationarity, the equality constraints, and the active inequality constraints. With $(e,\cA,\theta_t,\chi_t)$ fixed, the variation of the selected trajectory and multipliers with $\eta$ is described by a \emph{local continuation}: a continuous solution map $\eta\mapsto\omega^\star(\eta)$ satisfying \eqref{eq:mpc_kkt} on a neighborhood of $\widehat\eta_t^\cI$, with $\omega^\star(\widehat\eta_t^\cI)$ equal to the selected KKT solution. The following standard regularity conditions ensure that this continuation exists and is smooth on a specified neighborhood~\cite{robinson1980strong,fiacco1983sensitivity,bonnans2000perturbation}.

\begin{assum}[MPC regularity]
\label{ass:mpc}
At $(\theta_t,\chi_t,\widehat\eta_t^\cI)$, the linear independence constraint qualification, the strong second-order sufficient condition, and strict complementarity hold for $(e,\cA)$. There exists a certified strong-regularity radius $\rho_{\SR,t}>0$ such that the local continuation $\omega^\star(\eta)$ exists and is twice continuously differentiable on the strong-regularity ball $\cB_t(\widehat\eta_t^\cI,\rho_{\SR,t})$, with
\[
 F_\omega(\eta):=D_\omega F_{e,\cA}\bigl(\omega^\star(\eta);\theta_t,\chi_t,\eta\bigr)
\]
nonsingular throughout this ball. For each $e'\in\cE_t^{\rm cmp}$, the branch value $J_{\theta_t,e'}^\star(\chi_t,\cdot)$ is also twice continuously differentiable on this ball.
\end{assum}

\par Along the continuation $\omega^\star(\eta)$, the first-input deviation alone does not reveal whether the preferred branch or the active set changes. We therefore track four groups of quantities with $(e,\cA,\cE_t^{\rm cmp})$ fixed. The primal component of $\omega^\star(\eta)$ is denoted by $z_{t,e}^\star(\eta):=z_{\theta_t,e}^\star(\chi_t,\eta)$, and the corresponding first input is $u_{t,e}^\star(\eta):=S_uz_{t,e}^\star(\eta)$, satisfying $u_{t,e}^\star(\widehat\eta_t^\cI)=\widehat u_t^\cI$. Branch preference is monitored through the \emph{branch gaps} $\Delta_{t,e'}(\eta):=J_{\theta_t,e'}^\star(\chi_t,\eta)-J_{\theta_t,e}^\star(\chi_t,\eta)$ for $e'\in\cE_t^{\rm cmp}$, which are positive when branch $e$ has lower cost. Active-set invariance is monitored through the \emph{inactive-constraint margins} $s_{t,i}(\eta):=-g_i(z_{t,e}^\star(\eta);\chi_t,\eta)$ for $i\notin\cA$ and the active multipliers $\lambda_{t,i}^{\rm g}(\eta)$ associated with constraints $i\in\cA$ in $\omega^\star(\eta)$.

\begin{defn}[Decision signature]
\label{def:decision_signature}
With $(e,\cA,\cE_t^{\rm cmp})$ fixed, the \emph{decision signature} stacks the continued first input, branch gaps, inactive-constraint margins, and active multipliers, with each indexed family arranged in a prescribed order:
\begin{equation}
 \Psi_t(\eta):=\col\!\left(
 \begin{gathered}
 u_{t,e}^\star(\eta),\\
 \bigl(\Delta_{t,e'}(\eta)\bigr)_{e'\in\cE_t^{\rm cmp}},\\
 \bigl(s_{t,i}(\eta)\bigr)_{i\notin\cA},\\
 \bigl(\lambda_{t,i}^{\rm g}(\eta)\bigr)_{i\in\cA}
 \end{gathered}\right)\in\R^{n_\Psi}.
 \label{eq:decision_signature}
\end{equation}
\end{defn}
\noindent The last three groups in \eqref{eq:decision_signature} form the \emph{barrier coordinates} $\gamma_t(\eta)\in\R^{n_b}$, where $n_b:=n_\Psi-n_u$. Within the strong-regularity ball $\cB_t(\widehat\eta_t^\cI,\rho_{\SR,t})$, strict positivity $\gamma_t(\eta)\succ0$ ensures that branch $e$ remains preferred over $\cE_t^{\rm cmp}$ and that the continued solution retains the active set $\cA$. These coordinates define the local decision region below.

\begin{defn}[Strongly regular decision cell]
\label{def:decision_cell}
Consider the set of points in the strong-regularity ball at which all barrier coordinates are positive
\[
\mathcal P_t:=\set{\eta\in\cB_t(\widehat\eta_t^\cI,\rho_{\SR,t}):
\gamma_t(\eta)\succ0}.
\]
If $\gamma_t(\widehat\eta_t^\cI)\succ0$, the connected component
of $\mathcal P_t$ containing $\widehat\eta_t^\cI$ is called the
\emph{strongly regular decision cell} of $(e,\cA)$
relative to $\cE_t^{\rm cmp}$.
\end{defn}
\noindent Within this cell, the active set is unchanged, the same primal--dual continuation remains valid, and branch $e$ remains preferable to every branch in $\cE_t^{\rm cmp}$. A cost tie with a competing branch gives a zero branch gap and violates $\gamma_t(\widehat\eta_t^\cI)\succ0$, so no cell is defined in that case.
\subsection{Decision sufficiency and problem statement}
\label{sec:certification_problem}

\par Restoring the omitted factors moves the estimate from $\widehat\eta_t^\cI$ to $\eta_t^\full$. To assess whether the selected MPC decision remains valid, consider the segment
\begin{equation}
 \eta_t(s):=\widehat\eta_t^\cI+s(\eta_t^\full-\widehat\eta_t^\cI),
 \qquad s\in[0,1].
 \label{eq:information_segment}
\end{equation}
The local continuation of branch $e$ along this segment is called the \emph{selected-to-full continuation}.

\begin{defn}[Decision-sufficient factor set]
\label{def:decision_sufficiency}
Suppose that $\gamma_t(\widehat\eta_t^\cI)\succ0$, and let $\delta_{u,t}>0$ be a prescribed first-input tolerance. A selected factor set $\cI$ is called \emph{decision sufficient} at time $t$ if (a)~$\eta_t(s)$ lies in the strongly regular decision cell of Definition~\ref{def:decision_cell} for all $s\in[0,1]$, and (b)~$\norm{u_{t,e}^\star(\eta_t^\full)-\widehat u_t^\cI}_2<\delta_{u,t}$.
\end{defn}
\noindent Thus, restoring the omitted history preserves the active set and the preference for branch $e$ over the competing branches, while changing the first input on branch $e$ by less than $\delta_{u,t}$. Checking Definition~\ref{def:decision_sufficiency} directly would generally require solving the full-history estimation problem. This motivates the following problem.

\begin{prob}[Decision-sufficient history selection]
\label{prob:certification}
Given $\theta_t$, $\chi_t$, the arrival term $\phi_{t,0}$, the stored history $\mathcal H_t$, and the first-input tolerance $\delta_{u,t}$:
\begin{enumerate}[label=(\roman*), leftmargin=*]
  \item \emph{Certification}: certify that a selected factor set $\cI$ is decision sufficient without loading the omitted blocks $\set{\tau_{t,j}}_{j\in\mathcal J_t\setminus\cI}$ (Sections~\ref{sec:geometry} and \ref{sec:omission});
 \item \emph{Selection}: when certification in~(i) fails, determine which additional factors to retrieve to enlarge $\cI$ toward a certified set (Section~\ref{sec:attention}).
\end{enumerate}
\end{prob}

\begin{rem}[Full-history comparison]
\label{rem:full_history_comparison}
The comparison in Definition~\ref{def:decision_sufficiency} is made along the selected branch $e$. If decision sufficiency holds with $\cE_t^{\rm cmp}=\cE\setminus\set{e}$, then $e$ remains preferred over all other represented branches, so $u_{t,e}^\star(\eta_t^\full)=u_t^\full$ and condition~(b) directly bounds $\norm{u_t^\full-\widehat u_t^\cI}_2$. If $\cE$ additionally contains a global minimizer of \eqref{eq:branch_mpc} at $(\chi_t,\eta_t^\full)$, then $u_t^\full$ is the first input of a globally optimal solution. A convex MPC satisfying \cref{ass:mpc} belongs to this case.
\end{rem}

\section{MPC-Induced Attention Geometry}
\label{sec:geometry}

\par This section develops the MPC-induced attention geometry, a two-stage map from historical factors to the current control decision. Estimator inverse curvature first maps each factor gradient (represented online by its cached surrogate) to an influence key $\widetilde\xi_{t,j}$, describing how the factor can shift the parameter estimate. Primal--dual MPC sensitivity then maps this key to a factor-to-decision vector $c_{t,j}$, describing how that estimation shift affects the current MPC decision:
\begin{equation*}
\begin{aligned}
 \nabla\phi_{t,j}(\widehat\eta_t^\cI)
 &\xrightarrow{\text{estimator inverse curvature}}
 \widetilde\xi_{t,j},\\[-0.2em]
 \widetilde\xi_{t,j}
 &\xrightarrow{\text{MPC primal--dual sensitivity}}
 c_{t,j}.
\end{aligned}
\label{eq:intro_chain}
\end{equation*}
\subsection{Mapping factors to parameter-estimate influence}
\label{sec:influence}
\par This stage answers two questions: where the unknown full-history estimate $\eta_t^\full$ lies relative to the selected-factor estimate $\widehat\eta_t^\cI$, and how individual omitted factors contribute to their displacement. To enable this without retrieving the omitted raw blocks, each stored factor $j\in\mathcal J_t$ is paired with a compact cache containing a cache anchor point $\eta_{t,j}^{\rm a}$, the gradient $\nabla\phi_{t,j}(\eta_{t,j}^{\rm a})$ and Hessian $\nabla^2\phi_{t,j}(\eta_{t,j}^{\rm a})$ evaluated there, and the information needed to compute error bounds. The cache is initialized when the raw block is loaded and refreshed at $\widehat\eta_t^\cI$ after retrieval. Factors without such a cache are mandatorily retrieved.

\par Given a selected factor set $\cI$ and a trial radius $R\geq0$, each factor's cache allows for the computation of a surrogate gradient $\widetilde d_{t,j}(\eta)$ and a gradient envelope $\delta_{d,t,j}(R)\geq0$ that bounds its approximation error on the trial ball $\cB_t(\widehat\eta_t^\cI,R)$ within a certified domain $\cD_{t,j}\subseteq\cZ$. We define $\mathsf{GradValid}_t(\cI,R)$ to be true if and only if every omitted factor $j\in\mathcal J_t\setminus\cI$ satisfies both conditions
\begin{subequations}
\label{eq:grad_valid_cond}
\begin{align}
\cB_t(\widehat\eta_t^\cI,R)\subseteq\cD_{t,j}&,
  \label{eq:grad_domain}\\
  \sup_{\eta\in\cB_t(\widehat\eta_t^\cI,R)}
  \norm{\nabla\phi_{t,j}(\eta)-\widetilde d_{t,j}(\eta)}_{M_{\eta,t}^{-1}}
  &\leq\delta_{d,t,j}(R).
  \label{eq:grad_validity}
\end{align}
\end{subequations}
These yield the following displacement bound.
\begin{lem}[Selected-to-full displacement bound]
\label{lem:estimator_error}
Suppose \cref{ass:estimator} holds and $\mathsf{GradValid}_t(\cI,R)$ is true. Define the error bound
\begin{equation}
  \bar e_{\eta,t}(\cI;R) \!:=\! \mu_t^{-1}\Big( \varepsilon_{{\rm opt},t} \!+\! \norm{\sum_{j\notin\cI}\widetilde d_{t,j}(\widehat\eta_t^\cI)}_{M_{\eta,t}^{-1}} \!+\! \sum_{j\notin\cI}\delta_{d,t,j}(R) \Big),
  \label{eq:eta_bound}
\end{equation}
and define the whitened selected-to-full displacement $\zeta_t:=M_{\eta,t}^{1/2}(\eta_t^\full-\widehat\eta_t^\cI)$. If a \emph{self-consistency condition} $\bar e_{\eta,t}(\cI;R)\leq R$ holds, then the full-history estimate $\eta_t^\full$ is within the trial ball (i.e., $\eta_t^\full\in\cB_t(\widehat\eta_t^\cI,R)$), and
\begin{equation}
 \norm{\zeta_t}_2
 =
 \norm{\eta_t^\full-\widehat\eta_t^\cI}_{M_{\eta,t}}
 \leq\bar e_{\eta,t}(\cI;R).
 \label{eq:eta_error_result}
\end{equation}
\end{lem}
\begin{pf}
The proof is given in Appendix~\ref{sec:pf_lemma1}.
\end{pf}
\noindent The three terms in \eqref{eq:eta_bound} account, respectively, for the selected-solve stationarity residual, the net cached gradient of the omitted factors, and the worst-case cache approximation error. Lemma~\ref{lem:estimator_error} bounds the total selected-to-full displacement $\zeta_t$ but does not identify the contributions of each factor. We next use a Newton-type approximation to represent this displacement through individual factor contributions.

\par Define the whitened full-history curvature as $H_t^{\rm w}(\eta):=M_{\eta,t}^{-1/2}\nabla^2\Phi_t^\full(\eta)M_{\eta,t}^{-1/2}$. Let $B_t^{\rm ref}\succ0$ be a whitened reference curvature that can be obtained from the cached Hessians and the known arrival term $\phi_{t,0}$, held fixed during the current test. The same cached information provides an aggregate curvature envelope $\delta_{H,t}(R)\geq0$ bounding $\norm{B_t^{\rm ref}-H_t^{\rm w}(\eta)}_2$ on the trial ball. Let $\mu_t^{\rm ref}>0$ denote a lower eigenvalue bound for $B_t^{\rm ref}$. We define $\mathsf{CurvValid}_t(\cI,R)$ to be true if and only if
\begin{equation}
\begin{gathered}
 \lambda_{\min}(B_t^{\rm ref})\geq\mu_t^{\rm ref}>0,\\[-0.1em]
\displaystyle\sup_{\eta\in\cB_t(\widehat\eta_t^\cI,R)}
 \norm{H_t^{\rm w}(\eta)-B_t^{\rm ref}}_2
 \leq\delta_{H,t}(R).
\end{gathered}
 \label{eq:curvature_envelope}
\end{equation}
Then, for each factor with a valid cache, its \emph{key}, representing its influence on the parameter estimate in whitened coordinates, is defined as
\begin{equation}
  \widetilde\xi_{t,j}:=
  -(B_t^{\rm ref})^{-1}M_{\eta,t}^{-1/2}\widetilde d_{t,j}(\widehat\eta_t^\cI).
  \label{eq:influence_keys}
\end{equation}
The key gives a Newton-type approximation to factor $j$'s contribution to the selected-to-full displacement $\zeta_t$: in whitened coordinates, such a shift is approximately $-(H_t^{\rm w})^{-1}M_{\eta,t}^{-1/2}\nabla\phi_{t,j}$, and the key replaces the factor gradient by its cached value $\widetilde d_{t,j}(\widehat\eta_t^\cI)$ and the full-history curvature by $B_t^{\rm ref}$. The next lemma decomposes the displacement $\zeta_t$ into the sum of the omitted-factor keys $\widetilde\xi_{t,j}$ and bounds the decomposition error.
\begin{lem}[Displacement decomposition]
\label{lem:influence}
Suppose \cref{ass:estimator} holds, $\mathsf{GradValid}_t(\cI,R)$ and $\mathsf{CurvValid}_t(\cI,R)$ are true, and $\bar e_{\eta,t}(\cI;R)\leq R$. Define the error bounds
\begin{align}
   &\varepsilon_{\xi,t,j}(R):=
  \frac{\delta_{d,t,j}(R)}{\mu_t}
  +\frac{\delta_{H,t}(R)}
  {\mu_t\mu_t^{\rm ref}}
  \norm{\widetilde d_{t,j}(\widehat\eta_t^\cI)}_{M_{\eta,t}^{-1}},
  \label{eq:key_error}\\
  &\varepsilon_{{\rm rem},t}(\cI;R):=
  \frac{\varepsilon_{{\rm opt},t}}{\mu_t}
  +\sum_{j\notin\cI}\varepsilon_{\xi,t,j}(R).
  \label{eq:influence_error}
\end{align}
Then the selected-to-full displacement $\zeta_t$ is the sum of the omitted-factor keys $\widetilde\zeta_t:=\sum_{j\notin\cI}\widetilde\xi_{t,j}$ and a residual satisfying
\begin{equation}
  \norm{\zeta_t-\widetilde\zeta_t}_2
  \leq\varepsilon_{{\rm rem},t}(\cI;R).
  \label{eq:influence_decomposition}
\end{equation}
\end{lem}
\begin{pf}
The proof is given in Appendix~\ref{sec:pf_lemma2}.
\end{pf}
\noindent The two terms in $\varepsilon_{\xi,t,j}(R)$ account for surrogate-gradient error and reference-curvature error, respectively; $\varepsilon_{{\rm rem},t}(\cI;R)$ also includes the selected-solve residual.

\par Under the self-consistency condition, Lemma~\ref{lem:estimator_error} certifies that $\eta_t^\full$ lies within the trial ball and bounds the selected-to-full displacement $\zeta_t$. Lemma~\ref{lem:influence} then decomposes the displacement vector into individual factor contributions plus a bounded residual, so that their effects on the MPC decision can be assessed separately. Together, these results complete the mapping from historical factors to influence keys $\widetilde\xi_{t,j}$; the next subsection evaluates how these keys affect the MPC decision.
\subsection{Mapping parameter-estimate influence to the MPC decision}

\par Recall the decision signature $\Psi_t$ defined in \eqref{eq:decision_signature}. To evaluate how the keys affect the MPC decision, we compute its Jacobian $D_\eta\Psi_t$ at $\eta=\widehat\eta_t^\cI$, holding $\theta_t$ and $\chi_t$ fixed. This Jacobian describes how the first input, branch gaps, inactive-constraint margins, and active multipliers respond to small changes in $\eta$. At the selected-branch KKT solution, define $F_{\omega,t}:=D_\omega F_{e,\cA}$ and $F_{\eta,t}:=D_\eta F_{e,\cA}$, both evaluated at $\bigl(\omega^\star(\widehat\eta_t^\cI);\theta_t,\chi_t,\widehat\eta_t^\cI\bigr)$. Under \cref{ass:mpc}, the implicit-function theorem gives
\begin{equation}
  D_\eta\omega^\star
  =-F_{\omega,t}^{-1}F_{\eta,t}.
  \label{eq:eta_kkt_sensitivity}
\end{equation}
This sensitivity is computed using a factorization of $F_{\omega,t}$ followed by linear solves. Once $D_\eta\omega^\star$ is available, the first-input, margin, and multiplier rows of $D_\eta\Psi_t$ follow by the chain rule, without an additional KKT factorization. The branch-gap rows of $D_\eta\Psi_t$ also require information from the competing branches: for each $e'\in\cE_t^{\rm cmp}$, $D_\eta\Delta_{t,e'}=D_\eta J_{\theta_t,e'}^\star-D_\eta J_{\theta_t,e}^\star$, where each derivative can be obtained from the envelope theorem or the KKT sensitivity of its corresponding branch.

\par With $D_\eta\Psi_t$ available, we cannot directly compare the unnormalized responses, since the first input and barrier coordinates in $\Psi_t$ have different scales and allowable variations. We therefore normalize the first-input changes by the tolerance $\delta_{u,t}$ and changes in each barrier coordinate $\gamma_{t,b}$ of $\gamma_t$ by a certified barrier margin $m_{t,b}$ satisfying $0<m_{t,b}\leq\gamma_{t,b}(\widehat\eta_t^\cI)$ for $b=1,\ldots,n_b$. This gives the normalized decision metric
\begin{equation}
  M_{\Psi,t}:=
  \operatorname{blkdiag}\!\left(
  \delta_{u,t}^{-2}I_{n_u},\
  \diag(m_{t,1}^{-2},\ldots,m_{t,n_b}^{-2})
  \right).
\label{eq:decision_metric}
\end{equation}
Thus, a signature change with norm less than one in this metric ensures that the first-input deviation is below $\delta_{u,t}$ and all barrier coordinates remain positive.

\begin{defn}[Estimate-to-decision operator]
\label{def:geometry}
The metric-normalized \emph{estimate-to-decision operator} is
\begin{equation}
  \overline{\mathcal C}_t
  :=
  M_{\Psi,t}^{1/2}
  D_\eta\Psi_t(\widehat\eta_t^\cI)
  M_{\eta,t}^{-1/2}\in\R^{n_\Psi\times n_\eta},
  \label{eq:normalized_operator}
\end{equation}
where the bar denotes metric normalization. For each cached factor, define its first-order \emph{factor-to-decision vector} by
\begin{equation}
  c_{t,j}:=
  \overline{\mathcal C}_t\widetilde\xi_{t,j}.
  \label{eq:factor_to_decision_vector}
\end{equation}
\end{defn}
\noindent The operator acts from right to left: $M_{\eta,t}^{-1/2}$ converts the whitened key to the original parameter coordinates, $D_\eta\Psi_t$ computes its resulting first-order decision effect, and $M_{\Psi,t}^{1/2}$ normalizes that effect by the input tolerance and barrier margins. Hence, $c_{t,j}$~\eqref{eq:factor_to_decision_vector} describes the local influence of factor $j$ on the MPC decision, and a factor with a large key can have a small $c_{t,j}$ when the current decision is insensitive to its direction.

\par To avoid evaluating~\eqref{eq:factor_to_decision_vector} in full for every stored factor, we seek a low-rank representation of $\overline{\mathcal C}_t$ that captures the most decision-sensitive parameter directions. Let $q:=\min\{n_\Psi,n_\eta\}$ and consider the thin singular value decomposition (SVD)
\begin{equation}
\begin{aligned}
  \overline{\mathcal C}_t
  &=U_t\Sigma_tV_t\trans,
  \quad
  \Sigma_t=\diag(\sigma_{t,1},\ldots,\sigma_{t,q}),\\
  \sigma_{t,1}
  &\geq\cdots\geq\sigma_{t,q}\geq0.
\end{aligned}
\label{eq:operator_svd}
\end{equation}
The $h$th column $v_{t,h}$ of $V_t$ specifies a whitened parameter direction, ranked by its decision effect $\sigma_{t,h}$. For $r\in\set{0,\ldots,q}$, let $U_{t,r}$, $\Sigma_{t,r}$, and $V_{t,r}$ collect the leading $r$ singular components, and define the orthogonal projector $P_{t,r}:=V_{t,r}V_{t,r}\trans$, with $P_{t,0}:=0$. Each weighted direction $\sigma_{t,h}v_{t,h}$ serves as an MPC-induced \emph{query}. The \emph{query map}
\begin{equation}
Q_{t,r}:=\Sigma_{t,r}V_{t,r}\trans\in\R^{r\times n_\eta}
\label{eq:query_map}
\end{equation}
stacks the first $r$ queries as rows, and the \emph{query rank} $r$ counts retained singular components. Thus, the entries of $Q_{t,r}\widetilde\xi_{t,j}$ are the \emph{query--key responses} of factor $j$ along the retained $r$ most decision-relevant directions. Truncating the queries to rank $r$ raises three questions: the magnitude of the decision-response error when only $r$ directions are retained, the optimality of the SVD-based query selection, and the minimum rank required to preserve all first-order decision-relevant information. The following theorem addresses these in turn.

\begin{thm}[MPC-induced query subspace]
\label{thm:geometry}
Suppose \cref{ass:mpc} holds, let $0<R\leq\rho_{\SR,t}$, and fix $r\in\set{0,\ldots,q}$.
\begin{enumerate}
\item Let $\overline{\mathcal C}_t(\eta)$ denote \eqref{eq:normalized_operator} evaluated at $\eta$, with both metrics frozen at their values at $\widehat\eta_t^\cI$. Suppose
\begin{equation}
  \norm{
  \overline{\mathcal C}_t(\eta_1)
  -
  \overline{\mathcal C}_t(\eta_2)
  }_2
  \leq
  L_{\mathcal C,t}
  \norm{\eta_1-\eta_2}_{M_{\eta,t}}
  \label{eq:metric_lipschitz}
\end{equation}
for all $\eta_1,\eta_2\in\cB_t(\widehat\eta_t^\cI,R)$, where $L_{\mathcal C,t}\geq0$ is a certified bound on local Jacobian variation. Then, for every whitened displacement $\zeta\in\R^{n_\eta}$ satisfying $\widehat\eta_t^\cI+sM_{\eta,t}^{-1/2}\zeta\in\cB_t(\widehat\eta_t^\cI,R)$ for all $s\in[0,1]$,
\begin{align}
  &
  \norm{
  M_{\Psi,t}^{1/2}
  \left[
  \Psi_t(\widehat\eta_t^\cI+M_{\eta,t}^{-1/2}\zeta)
  -
  \Psi_t(\widehat\eta_t^\cI)
  \right]
  -
  U_{t,r}Q_{t,r}\zeta
  }_2
  \notag\\
  &\hspace{2em}
  \leq
  \sigma_{t,r+1}\norm{\zeta}_2
  +
  \frac{L_{\mathcal C,t}}{2}\norm{\zeta}_2^2.
  \label{eq:geometry_remainder}
\end{align}
Here, $\sigma_{t,q+1}:=0$ so that the bounds also cover $r=q$.

\item Let $\mathscr P_r$ be the set of orthogonal projectors on $\R^{n_\eta}$ with rank at most $r$. The SVD projector $P_{t,r}$ attains the smallest worst-case discarded linear decision effect over this class, namely:
\begin{equation}
  \inf_{P\in\mathscr P_r}
  \sup_{\norm{\zeta}_2\leq R}
  \norm{\overline{\mathcal C}_t(I-P)\zeta}_2
  =
  R\sigma_{t,r+1}.
  \label{eq:minimax_subspace}
\end{equation}

\item Finally, if a linear query map $Q\in\R^{n_Q\times n_\eta}$ is exactly first-order sufficient, meaning that $Q\zeta=0$ implies $\overline{\mathcal C}_t\zeta=0$ for every $\zeta\in\R^{n_\eta}$, then
\begin{equation}
  n_Q
  \geq
  \rank(Q)
  \geq
  \rank(\overline{\mathcal C}_t).
  \label{eq:query_rank_lower_bound}
\end{equation}
Conversely, with $r_t^\star:=\rank(\overline{\mathcal C}_t)$, the query map $Q_{t,r_t^\star}$ is exactly first-order sufficient and attains this lower bound with $n_Q=r_t^\star$.
\end{enumerate}
\end{thm}

\begin{pf}
Integrating $\overline{\mathcal C}_t(\eta)\zeta$ along the segment from $\widehat\eta_t^\cI$ to $\widehat\eta_t^\cI+M_{\eta,t}^{-1/2}\zeta$ expresses the normalized decision increment. Condition \eqref{eq:metric_lipschitz} bounds its remainder relative to $\overline{\mathcal C}_t\zeta$ by $L_{\mathcal C,t}\norm{\zeta}_2^2/2$. The SVD truncation has residual norm $\sigma_{t,r+1}$, proving \eqref{eq:geometry_remainder}. For any $P\in\mathscr P_r$, the inner supremum in \eqref{eq:minimax_subspace} equals $R\norm{\overline{\mathcal C}_t(I-P)}_2$. Since $\rank(\overline{\mathcal C}_tP)\leq r$, the Eckart--Young--Mirsky theorem gives the lower bound, attained by $P_{t,r}$~\cite{eckart1936lowrank}. Exact first-order sufficiency gives $\Ker(Q)\subseteq\Ker(\overline{\mathcal C}_t)$; rank--nullity and $\rank(Q)\leq n_Q$ yield \eqref{eq:query_rank_lower_bound}. Finally, $\Ker(Q_{t,r_t^\star})=\Ker(\overline{\mathcal C}_t)$ establishes attainability.
\end{pf}

\par Thus, by \eqref{eq:geometry_remainder}, the retained queries miss at most the rank-truncation term $\sigma_{t,r+1}\norm{\zeta}_2$ plus the nonlinear remainder $L_{\mathcal C,t}\norm{\zeta}_2^2/2$, and, by \eqref{eq:minimax_subspace}, no orthogonal projection of rank at most $r$ discards less worst-case linear effect than the SVD projector $P_{t,r}$. Moreover, \eqref{eq:query_rank_lower_bound} shows that $\rank(\overline{\mathcal C}_t)$ queries are necessary and sufficient to capture all first-order decision-relevant information.

\begin{rem}[Attention interpretation]
\label{rem:attention}
While inspired by neural attention~\cite{vaswani2017attention},
the proposed decision-sufficient history attention mechanism
is built on control-theoretic semantics. First, the query--key responses $Q_{t,r}\widetilde\xi_{t,j}$ are signed measures of first-order decision influence rather than softmax weights. Second, the factor-to-decision relation $c_{t,j}=U_t\bigl(\Sigma_tV_t\trans\widetilde\xi_{t,j}\bigr)$ provides a direct interpretation: $V_t\trans$ projects the cache-derived key onto decision-sensitive parameter directions, $\Sigma_t$ weights these components by their decision sensitivities, and $U_t$ expresses the result in normalized decision-signature coordinates. The queries therefore derive from ordered, orthogonal singular directions of a single operator, rather than separate learned attention heads. Here, $r$ counts retained directions, not an embedding dimension; $\rank(\overline{\mathcal C}_t)$ is the minimum required to retain all first-order decision-relevant information. Finally, the mechanism acts as a hard filter rather than a weighted blend of values: retrieval returns the original nonlinear factor $\phi_{t,j}$ and its raw block $\tau_{t,j}$ directly to the estimator.
\end{rem}

\section{Omission Certificate and Decision-Cell Preservation}
\label{sec:omission}

\par The preceding MPC-induced attention geometry maps historical factor influences to the MPC decision. We now construct an omission certificate, a worst-case upper bound on the aggregate decision effect of omitted factors. Its purpose is to certify that restoring the omitted history preserves the current decision cell---retaining the branch preference and active set and keeping the first-input deviation within tolerance.

To evaluate the decision effect of omitted keys, we separate the contributions from the retained query subspace and its orthogonal complement. For a query rank $r\in\set{0,\ldots,q}$, define the corresponding omitted tails
\begin{align*}
 \mathcal T_{t,r}(\cI)
&:=\sum_{j\notin\cI}
\norm{U_{t,r}Q_{t,r}\widetilde\xi_{t,j}}_2=\sum_{j\notin\cI}
\norm{Q_{t,r}\widetilde\xi_{t,j}}_2,
\\
 \mathcal R_{t,r}(\cI)
 &:=\sigma_{t,r+1}\sum_{j\notin\cI}
 \norm{(I_{n_\eta}-P_{t,r})\widetilde\xi_{t,j}}_2.
\end{align*}
Here, $\mathcal T_{t,r}$ bounds the query-aligned decision effect of the omitted factors, with $\mathcal T_{t,0}(\cI):=0$ when $r=0$. The orthogonal tail $\mathcal R_{t,r}$ bounds the remaining effect using the largest gain $\sigma_{t,r+1}$ outside the retained query subspace. Note that the tails bound only the first-order (linear) decision effect predicted by the cache-derived keys, so we must also account for the cache-induced decomposition residual and the linearization error. Combining these gives the \emph{omission certificate}
\begin{equation}
 \begin{aligned}
 \bar E_t(r,\cI;R):={}&\mathcal T_{t,r}(\cI)+\mathcal R_{t,r}(\cI)
 +\sigma_{t,1}\varepsilon_{{\rm rem},t}(\cI;R)\\
 &+\frac{L_{\mathcal C,t}}{2}\bar e_{\eta,t}^2(\cI;R).
 \end{aligned}
 \label{eq:omission_certificate}
\end{equation}
The third term corrects the displacement approximation: \eqref{eq:influence_decomposition} bounds the error between the true displacement $\zeta_t$ and the key sum $\widetilde\zeta_t$ by $\varepsilon_{{\rm rem},t}$, and the linear decision map can amplify this error by at most $\sigma_{t,1}$. The fourth term bounds the nonlinear Taylor remainder, combining \eqref{eq:geometry_remainder} with the displacement bound $\norm{\zeta_t}_2\leq\bar e_{\eta,t}(\cI;R)$ in \eqref{eq:eta_error_result}. Therefore, $\bar E_t$ is a dimensionless upper bound on the fraction of the decision-signature margins that would be consumed if all omitted historical data were retrieved.

\begin{defn}[Decision-sufficiency test]
\label{def:sufficiency_test}
Let $\beta_t\in(0,1)$ be a retained-margin fraction. The \emph{decision-sufficiency test} passes for $(r,\cI,R)$ if and only if
\begin{subequations}
\label{eq:decision_test}
\begin{align}
 &\mathsf{GradValid}_t(\cI,R),\quad
 \mathsf{CurvValid}_t(\cI,R),
 \label{eq:decision_test_validity}\\
 &\bar e_{\eta,t}(\cI;R)\leq R<\rho_{\SR,t},
 \label{eq:decision_test_radius}\\
 &\bar E_t(r,\cI;R)<1-\beta_t.
 \label{eq:decision_test_signature}
\end{align}
\end{subequations}
\end{defn}
\noindent The three conditions validate the gradient and curvature envelopes in \eqref{eq:grad_valid_cond} and \eqref{eq:curvature_envelope}, place the full-history estimate inside the strong-regularity ball, and reserve a fraction $\beta_t$ of the input tolerance and certified barrier margins.

\begin{thm}[Decision-cell preservation]
\label{thm:decision_cell}
Suppose Assumptions~\ref{ass:estimator} and \ref{ass:mpc} hold and \eqref{eq:metric_lipschitz} holds on $\cB_t(\widehat\eta_t^\cI,\rho_{\SR,t})$. If the test~\eqref{eq:decision_test} passes for $(r,\cI,R)$, then the following statements hold along the segment~\eqref{eq:information_segment}.
\begin{enumerate}
 \item The entire segment lies in the strong-regularity ball, and for every $s\in[0,1]$,
 \begin{equation}
 \norm{M_{\Psi,t}^{1/2}
 [\Psi_t(\eta_t(s))-\Psi_t(\widehat\eta_t^\cI)]}_2
 \leq\bar E_t(r,\cI;R)<1-\beta_t.
 \label{eq:uniform_decision_bound}
 \end{equation}
 \item Every represented branch gap, inactive-constraint margin, and active multiplier remains strictly positive along the segment. More precisely, for each barrier coordinate $b\in\set{1,\ldots,n_b}$,
 \begin{equation}
 \gamma_{t,b}(\eta_t(s))>\beta_t m_{t,b}>0,
 \qquad s\in[0,1].
 \label{eq:barrier_preservation}
 \end{equation}
 Thus, the active set remains $\cA$, and branch $e$ remains preferable to every represented competitor in $\cE_t^{\rm cmp}$ along the segment.
 \item The first-input deviation satisfies
 \begin{equation}
 \norm{u_{t,e}^\star(\eta_t^\full)
 -\widehat u_t^\cI}_2
 <(1-\beta_t)\delta_{u,t}.
 \label{eq:action_error}
 \end{equation}
 If $\cE_t^{\rm cmp}=\cE\setminus\set{e}$, the same bound holds for $\norm{u_t^\full-\widehat u_t^\cI}_2$ by \cref{rem:full_history_comparison}.
\end{enumerate}
Consequently, the selected factor set $\cI$ is decision sufficient in the sense of Definition~\ref{def:decision_sufficiency}.
\end{thm}

\begin{pf}
By \cref{lem:estimator_error} and \eqref{eq:decision_test_radius}, $\norm{\eta_t^\full-\widehat\eta_t^\cI}_{M_{\eta,t}}\leq\bar e_{\eta,t}(\cI;R)\leq R<\rho_{\SR,t}$; the entire segment therefore lies in the ball by convexity. With $\zeta_t$ and $\widetilde\zeta_t$ as in \cref{lem:influence}, $\norm{\zeta_t-\widetilde\zeta_t}_2\leq\varepsilon_{{\rm rem},t}(\cI;R)$. For each omitted key, the SVD gives
\begin{align*}
 \norm{\overline{\mathcal C}_t\widetilde\xi_{t,j}}_2
 \leq{}&\norm{Q_{t,r}\widetilde\xi_{t,j}}_2
 +\sigma_{t,r+1}\norm{(I-P_{t,r})\widetilde\xi_{t,j}}_2.
\end{align*}
Summing over the omitted factors and using $\norm{\overline{\mathcal C}_t}_2=\sigma_{t,1}$ bounds the linearized signature displacement by the first three terms in \eqref{eq:omission_certificate}. At a path point $s\in[0,1]$, the linear influence and decomposition-residual terms scale by $s$, while the Taylor remainder is bounded by $L_{\mathcal C,t}s^2\norm{\zeta_t}_2^2/2$. Taylor's formula and \cref{lem:estimator_error}, together with $s\leq1$, therefore bound the nonlinear remainder by $L_{\mathcal C,t}\bar e_{\eta,t}^2(\cI;R)/2$ and establish \eqref{eq:uniform_decision_bound} along the entire segment.

The segment remains inside the strong-regularity ball, so $F_\omega(\eta_t(s))$ is nonsingular throughout by \cref{ass:mpc}. At $s=0$, every normalized scalar barrier is at least one. Equation \eqref{eq:uniform_decision_bound} limits the absolute normalized change of every coordinate to less than $1-\beta_t$, so each barrier exceeds $\beta_t$ times its certified margin. Since $\eta_t(s)$ is continuous, starts at the center, and keeps all barriers positive within the strong-regularity ball, it remains in the same decision cell, which proves \eqref{eq:barrier_preservation}. The first-input block of the same bound gives \eqref{eq:action_error}; the comparison with $u_t^\full$ follows from \cref{rem:full_history_comparison}.
\end{pf}

\par The test is sufficient but not necessary: failure may reflect conservative bounds rather than an insufficient factor set. Minimizing retrieval and query cost subject to \eqref{eq:decision_test} is combinatorial. Rather than solve this problem globally, the adaptive procedure developed next evaluates a prioritized sequence of nested selected factor sets, stopping at the first candidate that passes the decision-sufficiency test.

\section{Adaptive Certify--Expand History Attention}
\label{sec:attention}

\par This section converts the preceding theoretical results into an online history-selection procedure, summarized in Algorithm~\ref{alg:attention}. At each sampling instant, the controller ranks the historical factors by their predicted decision influence and retrieves them progressively, updating the estimator and the MPC at every expansion round. The decision-sufficiency test supplies the stopping rule, and a passing candidate is subjected to a separate robust release test before execution, with a feasible backup used otherwise. In Algorithm~\ref{alg:attention}, each operation is written as a function in typewriter font, with its last arguments being the equations that define it, and the name of each function is given in parentheses where it is described below.

\par The posterior geometry of Section~\ref{sec:geometry} is evaluated at the selected-factor estimate $\widehat\eta_t^\cI$, whereas this estimate is available only after the factors have been ranked to obtain $\cI$. Therefore, the initial ranking is computed from the geometry of Section~\ref{sec:geometry} evaluated with the predictive information already available, and a superscript ``$-$'' denotes these predictive quantities. For example, the predictive anchor $\eta_t^-\in\cZ$ and the predictive reference curvature $B_t^-\succ0$ can be obtained from the arrival term $\phi_{t,0}$ and from the cached Hessians, respectively. Substituting $\eta_t^-$ and $B_t^-$ into \eqref{eq:influence_keys} gives the predictive keys $\widetilde\xi_{t,j}^-$ (\texttt{Key}), and the predictive query map $Q_{t,r}^-$ is constructed (\texttt{Query}) from the preceding MPC solution at a parameter estimate fixed before retrieval, such as $\eta_t^-$ or the previously released estimate. The score $\widetilde a_{t,j}^-(r):=\norm{Q_{t,r}^-\widetilde\xi_{t,j}^-}_2$ then ranks the factors by their predicted first-order decision effect along the $r$ retained query directions, with this predictive geometry held fixed throughout sampling instant $t$.

\begin{algorithm2e}[tb]
\caption{Adaptive Certify--Expand History Attention.}
\label{alg:attention}
\SetAlFnt{\small}
\SetKw{KwBreak}{break}
\SetArgSty{textnormal}
\KwIn{$\theta_t$, $\chi_t$, $\{\tau_{t,j}\}_{j\in\mathcal J_t}$, caches, $\cI_t^{\rm m}$, $z_t^{\rm b}$, $T_t^{\max}$, $\{(r_t^{(\ell)},k_t^{(\ell)},R_t^{(\ell)})\}_{\ell=0}^{N_t^{\rm att}}$}
\KwOut{$z_t^{\rm exec}$, $u_t^{\rm exec}$; $(r_t,\cI_t,R_t)$ if released}
\textbf{Initialization:}\\
$z_t^{\rm exec}\leftarrow z_t^{\rm b}$, $\cI\leftarrow\cI_t^{\rm m}$;\,\,\texttt{Retrieve}$(\cI_t^{\rm m})$\;
\textbf{Stage 1: Predictive ranking}\\
$\widetilde\xi_{t,j}^-\leftarrow\texttt{Key}(\eta_t^-,B_t^-;\,\eqref{eq:influence_keys})$, $j\in\mathcal J_t$\;
$Q_{t,q}^-\leftarrow\texttt{Query}(\eta_t^-;\,\eqref{eq:query_map})$\;
\textbf{Stage 2: Certify--expand}\\
\For{$\ell\leftarrow0$ \KwTo $N_t^{\rm att}$}{
  \lIf{$\neg\,\texttt{TimeLeft}(T_t^{\max})$}{\KwBreak}
  $(r,k,R)\leftarrow(r_t^{(\ell)},k_t^{(\ell)},R_t^{(\ell)})$\;
  $\cI\leftarrow\texttt{Extend}(\cI,k;\,\widetilde a_{t,j}^-(r))$\;
  \texttt{Retrieve}$(\cI)$\;
  $\widehat\eta_t^\cI\leftarrow\texttt{SolveEst}(\cI;\,\eqref{eq:reduced_estimator},\eqref{eq:estimator_tolerance})$\;
  $z_t^{\rm c}\leftarrow\texttt{SolveMPC}(\theta_t,\chi_t,\widehat\eta_t^\cI;\,\eqref{eq:mpc_policy})$\;
  $(\bar e_{\eta,t},\bar E_t)\leftarrow\texttt{Certify}(r,\cI,R;\,\eqref{eq:eta_bound},\eqref{eq:omission_certificate})$\;
  \If{\eqref{eq:decision_test}}{
    \If{$\texttt{Release}(z_t^{\rm c},T_t^{\max})$}{
      $z_t^{\rm exec}\leftarrow z_t^{\rm c}$;\,\,$(r_t,\cI_t,R_t)\leftarrow(r,\cI,R)$\;
    }
    \KwBreak\;
  }
}
\textbf{Stage 3: Execution}\\
$u_t^{\rm exec}\leftarrow S_u z_t^{\rm exec}$;\,\,$z_{t+1}^{\rm b}\leftarrow\texttt{Shift}(z_t^{\rm exec})$\;
\end{algorithm2e}

\par The mandatory factors, collected in $\cI_t^{\rm m}$, are those required by the estimator architecture and those without a valid cache at the predictive anchor $\eta_t^-$, and the arrival term $\phi_{t,0}$ is always retained without being ranked. Starting from $\cI_t^{\rm m}$, the controller follows a finite schedule $\set{(r_t^{(\ell)},k_t^{(\ell)},R_t^{(\ell)})}_{\ell=0}^{N_t^{\rm att}}$, where $\ell$ indexes the $N_t^{\rm att}+1$ expansion rounds. The query ranks and the target factor counts are nondecreasing, satisfying $0\leq r_t^{(\ell)}\leq q$ and $\abs{\cI_t^{\rm m}}\leq k_t^{(\ell)}\leq L_t$, and the trial radii $R_t^{(\ell)}$ are strictly positive. At round $\ell$, provided that sufficient time remains before the prescribed release deadline $T_t^{\max}$ (\texttt{TimeLeft}), the controller retains the previous selection and adds the highest-scoring unselected factors under rank $r_t^{(\ell)}$ until $\abs{\cI_t^{(\ell)}}=k_t^{(\ell)}$ (\texttt{Extend}). After the new blocks have been retrieved (\texttt{Retrieve}), the estimator and the MPC are updated (\texttt{SolveEst} and \texttt{SolveMPC}, respectively), with every retrieved factor keeping its original residual and physical weight. Then, the posterior quantities entering \eqref{eq:decision_test} are recomputed at the updated estimate $\widehat\eta_t^{\cI_t^{(\ell)}}$ (\texttt{Certify}). Note that the omission certificate need not decrease from one round to the next as more factors are retrieved. A failed test leads to the next scheduled round, while the first passing round supplies the candidate plan $z_t^{\rm c}$. If the schedule is exhausted or insufficient time remains, the procedure executes the backup.

\par The omission certificate provides decision fidelity, but it does not provide constraint satisfaction under uncertainty. Therefore, a separate robust release test (\texttt{Release}) must verify that the hard constraints and the terminal condition hold for all admissible uncertainties before a certified candidate is released unchanged. In a tube MPC design, for example, these conditions can be verified with a tube that encloses the possible state trajectories under uncertainty~\cite{mayne2000mpc,rawlings2024mpc}. If the release test fails or no candidate is released by $T_t^{\max}$, the controller applies the first input of a feasible backup plan $z_t^{\rm b}$ locked before retrieval. Moreover, starting from an initially feasible backup, the shift and terminal conditions of the robust design ensure that shifting the executed plan and appending its terminal control law (\texttt{Shift}) produces a feasible backup $z_{t+1}^{\rm b}$ for the next step. Hence, recursive constraint satisfaction is inherited from the robust design, provided that the release test is valid and the backup execution meets the deadline. The input applied to the plant is $u_t=u_t^{\rm exec}$, and when a certified candidate is released, its passing triple is denoted by $(r_t,\cI_t,R_t)$, with $k_t:=\abs{\cI_t}$ denoting the number of selected factors.

\par Overall, the proposed procedure separates efficiency, fidelity, and safety into three layers: predictive ranking determines which factors are retrieved first; posterior certification determines whether the selected factor set preserves the decision within tolerance; the release test and backup govern execution safety under the stated robust MPC conditions. This separation embeds the MPC-induced attention geometry and omission certificates developed in Sections~\ref{sec:geometry}--\ref{sec:omission} within a complete online retrieval-and-control procedure.

\section{Shared-KKT Compatibility with MPC-RL}
\label{sec:mpcrl}

The sensitivity calculation for history attention in Section~\ref{sec:geometry} has a further computational consequence. Parametric MPC can serve as a structured policy approximator in reinforcement learning (RL)~\cite{gros2020datadriven,cai2023energy}. Differentiating this policy requires the sensitivity $D_\theta\omega^\star$ to the MPC parameters, whereas history attention requires the sensitivity $D_\eta\omega^\star$ to the parameter estimate. Both are obtained from the same selected-branch KKT matrix.

\par Fix a sampling instant at which a candidate is released, and evaluate all derivatives at $(\omega^\star;\theta_t,\chi_t,\widehat\eta_t^{\cI_t})$, with $F_{\omega,t}$ and $F_{\eta,t}$ as in Section~\ref{sec:geometry} and $F_{\theta,t}:=D_\theta F_{e,\cA}$. Suppose that $F_{e,\cA}$ is continuously differentiable in $(\omega,\theta)$ and that, with the selected factors and their estimate held fixed, the selected branch and active set remain valid locally as $\theta$ varies. Under \cref{ass:mpc}, the implicit-function theorem then gives the multiple-right-hand-side system
\begin{equation}
 F_{\omega,t}
 \begin{bmatrix}D_\eta\omega^\star&D_\theta\omega^\star\end{bmatrix}
 =-\begin{bmatrix}F_{\eta,t}&F_{\theta,t}\end{bmatrix}.
 \label{eq:shared_kkt}
\end{equation}
The first block $D_\eta\omega^\star$ is \eqref{eq:eta_kkt_sensitivity}, which yields the selected-branch rows of the estimate-to-decision operator. The first-input rows of the second block $D_\theta\omega^\star$ form the policy Jacobian $D_\theta\pi_{\theta_t}$, the sensitivity of the first planned input to the MPC parameters. Thus, once the posterior attention calculation has factored $F_{\omega,t}$, the policy Jacobian requires only additional back-substitutions with the $n_\theta$ columns of $F_{\theta,t}$. By eliminating a second KKT factorization, this shared-KKT compatibility can substantially reduce the additional computation cost of policy differentiation when history attention and MPC-RL are used together.

\section{Numerical Evaluation}
\label{sec:experiments}
 
\par The experiments evaluate three aspects of the proposed framework: (i) whether the MPC-induced queries retrieve the historical factors that matter to the current control decision; (ii) the validity and conservatism of the omission certificate; and (iii) whether the certify--expand procedure preserves full-history decision quality in closed loop while reducing computational cost. A convex benchmark in Section~\ref{sec:exp_convex} examines (i)--(ii), while a nonlinear autonomous surface vessel (ASV) example in Section~\ref{sec:exp_asv} examines (iii). Section~\ref{sec:exp_kkt} further assesses the computational benefit of shared-KKT reuse. 

\par Throughout, \texttt{Proposed} denotes the decision-sufficient history attention method, while \texttt{Full} uses the full-history estimator followed by the same MPC and serves as an offline reference, and \texttt{Recent-$k$} is a baseline retaining the $k$ most recent factors. All runs use a single thread on an Intel Core i7-1165G7 CPU with Python~$3.12$. The convex benchmark uses OSQP~$1.1$, and the ASV study uses CasADi~$3.8$ with IPOPT. For brevity, further details are provided in the supplementary material, including the experimental settings (S1), estimator bounds from cached derivatives (S2), and MPC regularity constants (S3). Code and configuration files are available at \url{https://github.com/vegewenqi/Decision-Sufficient-Attention}.


\subsection{Convex benchmark}
\label{sec:exp_convex}

\par Consider a discrete-time mass--spring--damper system $x_{t+1}=A(\eta^\circ)x_t+Bu_t$, with $A(\eta)=A_0+\eta_1A_1+\eta_2A_2$ and known matrices $A_0,A_1,A_2,B$. The unknown constant vector $\eta^\circ=[\eta_1^\circ,\eta_2^\circ]\trans$ captures damping and stiffness shifts. We estimate $\eta^\circ$ from scalar observations $y_j=g_j\trans\eta^\circ+v_j$, where $g_j\in\R^2$ is a known regressor and $v_j$ is measurement noise. The history factor for observation $j$ is defined as a convex loss
\begin{equation}
 \phi_{t,j}(\eta)=\tfrac12(g_j\trans\eta-y_j)^2
 +\tfrac{c_4}{4}(g_j\trans\eta-y_j)^4,
 \quad c_4>0.
 \label{eq:oracle_data_factor}
\end{equation}
The arrival term is chosen as the quadratic prior $\phi_{t,0}(\eta)=\tfrac12\norm{\eta-\eta_{\rm pr}}_{\Lambda_{\rm pr}}^2$, where $\eta_{\rm pr}$ is the prior mean and $\Lambda_{\rm pr}\succ0$ is its weighting matrix. The MPC is a quadratic program that tracks a position reference, subject to box constraints on position, velocity, and input.

\par We construct a synthetic history ordered from oldest to newest: $50$ factors informative about damping, $15$ informative about stiffness, and $135$ weakly informative factors. One further weakly informative observation arrives per step, mimicking a growing record where informative data become increasingly old while recent data carry little information. We test two scenarios: fast motion, where the control input is mainly sensitive to damping, and set-point holding followed by a reversal, where the input during holding is mainly sensitive to stiffness. This setup tests whether the history selection serves the current control need, rather than merely relying on recency or estimation influence. 

\par\noindent\textit{Implementation details.} For the initial ranking, the predictive keys are evaluated at the prior mean $\eta_t^-=\eta_{\rm pr}$, and the query map $Q_{t,r}^-$ is formed at the previously released estimate. For the decision-sufficiency test~\eqref{eq:decision_test}, each factor's cached gradient and Hessian define its surrogate gradient $\widetilde d_{t,j}(\eta)$, while the prior Hessian and all cached factor Hessians determine the whitened reference curvature $B_t^{\rm ref}$. The quartic loss~\eqref{eq:oracle_data_factor} yields closed-form error envelopes $\delta_{d,t,j}(R)$ and $\delta_{H,t}(R)$; its quadratic term and the prior give a curvature lower bound $\mu_t$ valid throughout $\cZ$. Neumann-series bounds for the selected KKT system yield the regularity radius $\rho_{\SR,t}$ and the Jacobian variation bound $L_{\mathcal C,t}$. Sections~S2 and~S3 of the supplementary material detail the estimator and MPC bounds, respectively.

\begin{figure}[t]
\centering
\includegraphics[width=0.95\columnwidth]{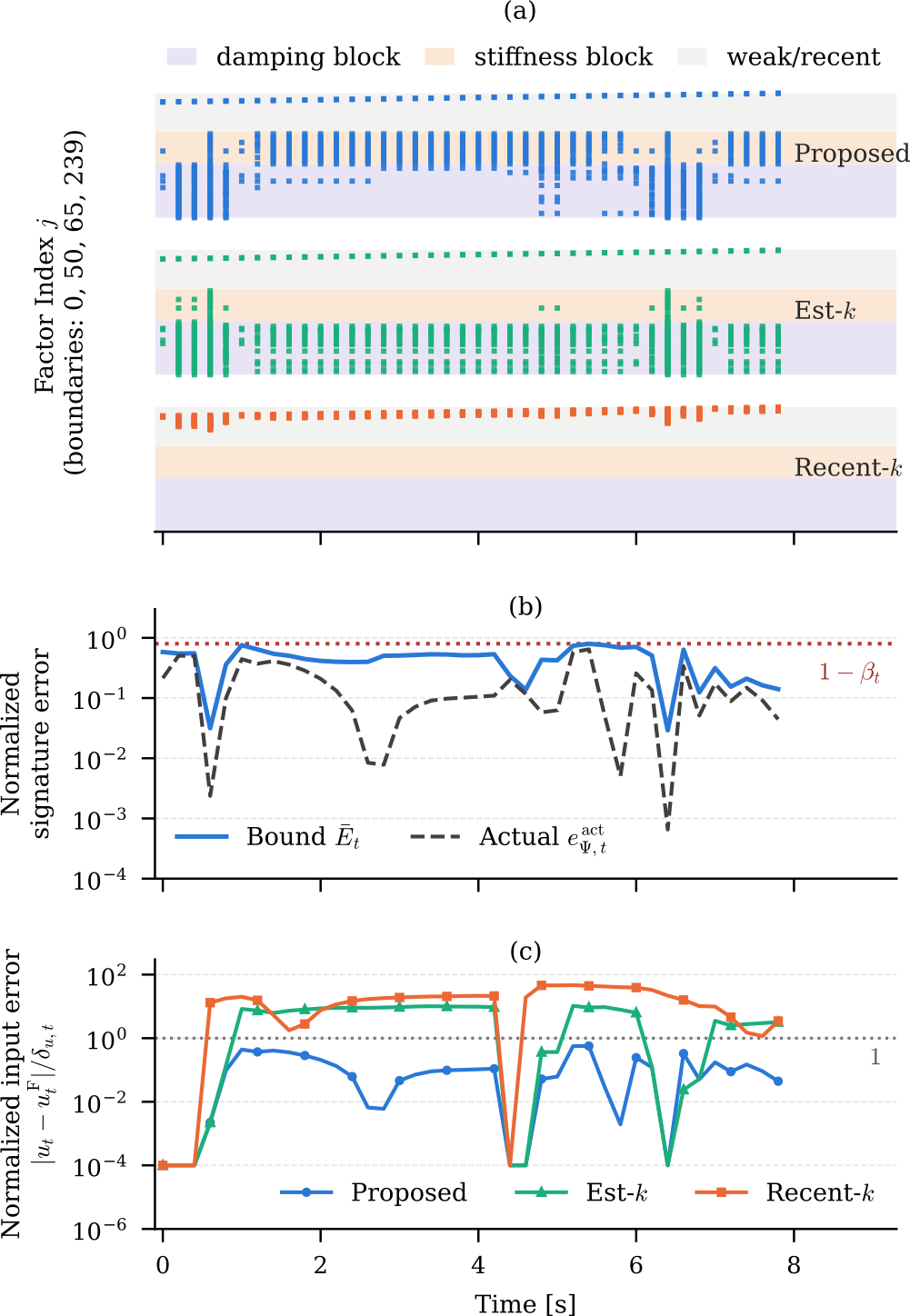}
\caption{Comparison of different history-selection methods for a representative trial of the set-point holding scenario. (a) Factors retrieved by \texttt{Proposed}, \texttt{Est-$k$}, and \texttt{Recent-$k$}; shading marks the damping, stiffness, and weak blocks. (b) Certificate $\bar E_t$, realized error $e_{\Psi,t}^{\rm act}$, and acceptance threshold $1-\beta_t$. (c) First-input error $\norm{u_t^{\rm exec}-u_t^\full}_2/\delta_{u,t}$; the dotted line marks an error equal to $\delta_{u,t}$.}
\label{fig:oracle_retrieval}
\end{figure}

\par The baselines used in this study are \texttt{Recent-$k$} and \texttt{Est-$k$}, where \texttt{Est-$k$} selects the $k$ factors with the largest predicted influence on the parameter estimate, i.e., the largest predictive-key norms $\norm{\widetilde\xi_{t,j}^-}_2$. For a fair comparison, \texttt{Recent-$k$} and \texttt{Est-$k$} select the same number of factors $k_t$ as \texttt{Proposed} at each step. Fig.~\ref{fig:oracle_retrieval} illustrates a representative set-point holding trial. As can be seen in panel~(a), \texttt{Recent-$k$} selects only weakly informative factors, while \texttt{Est-$k$} retains mainly the damping block because it has the largest estimation influence. In contrast, \texttt{Proposed} selects the stiffness or damping block according to the current control need. Panel~(b) compares the omission certificate $\bar E_t$ with the realized normalized decision-signature error
\begin{equation}
 e_{\Psi,t}^{\rm act}:=
 \norm{M_{\Psi,t}^{1/2}
 [\Psi_t(\eta_t^\full)-\Psi_t(\widehat\eta_t^{\cI_t})]}_2,
 \label{eq:evaluation_signature_error}
\end{equation}
and panel~(c) shows the resulting first-input deviation normalized by the input tolerance $\delta_{u,t}=0.02$.

\par Across the two scenarios and $10$ test seeds ($800$ decisions in total), \texttt{Proposed} uses a median of $8.3$\% of the available factors. The certificate exceeds the realized signature error in every decision, with a minimum bound-to-error ratio of $1.09$ and a median ratio of $3.4$ (10th--90th percentiles: $1.3$--$25$). An offline audit, at numerical tolerance $\varepsilon_{\rm num}=10^{-7}$, finds no violations of \eqref{eq:eta_error_result} or \eqref{eq:uniform_decision_bound}, and no mismatch with the predicted active set. The $95$th percentile of the normalized first-input error is $0.43$ for \texttt{Proposed}, $11.3$ for \texttt{Est-$k$}, and $46.3$ for \texttt{Recent-$k$}. Since \texttt{Est-$k$} and \texttt{Proposed} use the same predictive keys and factor counts, their difference reflects the benefit of the MPC-induced query. Overall, in this benchmark, query-guided selection substantially reduces input deviations using a small fraction of the history, while the certificate bounds the observed decision changes and provides a verified stopping rule for retrieval. Moreover, because the MPC is convex, $\cE$ contains a single branch, and so the certification of \cref{thm:decision_cell} applies to the global full-history input $u_t^\full$ (as discussed in \cref{rem:full_history_comparison}).
\subsection{Autonomous surface vessel case study}
\label{sec:exp_asv}

\par The next study considers a nonlinear planar ASV navigating a channel with two narrow turns. Its position is $p\in\R^2$, heading is $\psi$, body velocity is $\nu\in\R^3$ (surge, sway, and yaw rate), and the control input is $u=f_{\rm thr}=\col(f_L,f_R)$, representing the left and right thruster forces. The dynamics are
\begin{equation*}
\begin{aligned}
 \dot p&=\mathcal R(\psi)\nu_{1:2}+\nu_c,\qquad
 \dot\psi=\nu_3,\\ M_v\dot\nu&+C_v(\nu)\nu+D_v(\nu;c_D)\nu
 =B_v(\kappa)f_{\rm thr}+w,
\end{aligned}
\label{eq:asv_model}
\end{equation*}
where $\mathcal R(\psi)$ is the planar rotation matrix; $M_v$, $C_v$, $D_v$, and $B_v$ are the inertia, Coriolis, drag, and thrust matrices, respectively; and $w$ is a bounded disturbance force. The estimator identifies the unknown parameter vector $\eta^\circ=\col(\nu_c,c_D,\kappa_L,\kappa_R)\in\cZ\subset\R^5$, which collects the water-current velocity $\nu_c\in\R^2$, the drag multiplier $c_D$, and the thruster gains $\kappa=\col(\kappa_L,\kappa_R)$. The MPC is a nonlinear program that tracks a reference path and keeps the vessel within the channel boundaries, subject to speed, yaw-rate, and thrust limits.

\par Each historical block contains $25$ one-step transitions. From oldest to newest, the history consists of $12$ maneuver blocks informative about drag and thruster gains, $8$ invalid blocks biased by unmodeled external forces, and $L_t-20$ nearly uninformative moored blocks recorded with thrusters off and no position fix. Rollouts are initialized with $L_t\in\{200,800,3200\}$ historical blocks, with the moored interval containing $180$, $780$, and $3180$ blocks, respectively; new closed-loop blocks are appended during the rollout. Each block $j$ contributes the pseudo-Huber history factor~\cite{barron2019general}
\begin{equation}
 \phi_{t,j}(\eta)=\sum_{i=1}^{n_\varrho}\varsigma_{t,j,i}\,
 s_{\rm h}^2\Bigl(\sqrt{1+[\varrho_{t,j}(\eta)]_i^2/s_{\rm h}^2}-1\Bigr),
 \label{eq:asv_data_factor}
\end{equation}
where $\varrho_{t,j}(\eta)=G_{t,j}\eta-y_{t,j}$ stacks $n_\varrho$ residual components for block $j$. The matrix $G_{t,j}\in\R^{n_\varrho\times5}$ and vector $y_{t,j}\in\R^{n_\varrho}$ are constructed from the recorded transition data, while $\varsigma_{t,j,i}\geq0$ and $s_{\rm h}>0$ are prescribed weights and scale. The quadratic prior $\phi_{t,0}$ has the same form as in the convex benchmark. Overall, this setup is constructed to test whether the method can recover old informative blocks, exclude blocks flagged as
invalid, and limit computational growth as uninformative history accumulates.

\par\noindent\textit{Implementation details.} The ASV uses the same cache construction as the convex benchmark for $\widetilde d_{t,j}(\eta)$ and $B_t^{\rm ref}$. A bound on the third derivative of the pseudo-Huber loss~\eqref{eq:asv_data_factor} gives the error envelopes $\delta_{d,t,j}(R)$ and $\delta_{H,t}(R)$. Cached residual bounds give a lower bound on each row's curvature over the current trial ball; combining these contributions with the prior Hessian yields $\mu_t$ (Section~S2 of the supplementary material). For the nonlinear MPC, $\rho_{\SR,t}$ is set to the calibration radius, and $L_{\mathcal C,t}$ is calibrated offline from changes in the decision Jacobian between validation points with the same active set (Section~S3). Before the $100\,\mathrm{ms}$ deadline, the ASV release test checks channel and thrust limits by simulating the first five candidate inputs at the vertices of a box around $\widehat\eta_t^\cI$.

\par We compare \texttt{Proposed} with \texttt{Full} and two fixed-window baselines, \texttt{Recent-$k$} and \texttt{Arrival}, both using a window size $k=8$ chosen on validation rollouts. \texttt{Arrival} follows a standard MHE structure: it retains the $k$ most recent blocks as raw factors and summarizes older information in the arrival term $\phi_{t,0}$ of \eqref{eq:estimators}. In our implementation, each block leaving the window adds its second-order Taylor model to $\phi_{t,0}$, where it remains fixed thereafter. A diagnostic flags the $8$ invalid blocks before the rollout starts. \texttt{Full} and \texttt{Proposed} remove them from $\mathcal H_t$, whereas \texttt{Arrival} has already absorbed them into $\phi_{t,0}$, from which they cannot be removed. As for \texttt{Recent-$k$}, the window contains only recent moored data and misses the older informative maneuvers.

\begin{figure*}[t]
\centering
\includegraphics[width=0.9\textwidth]{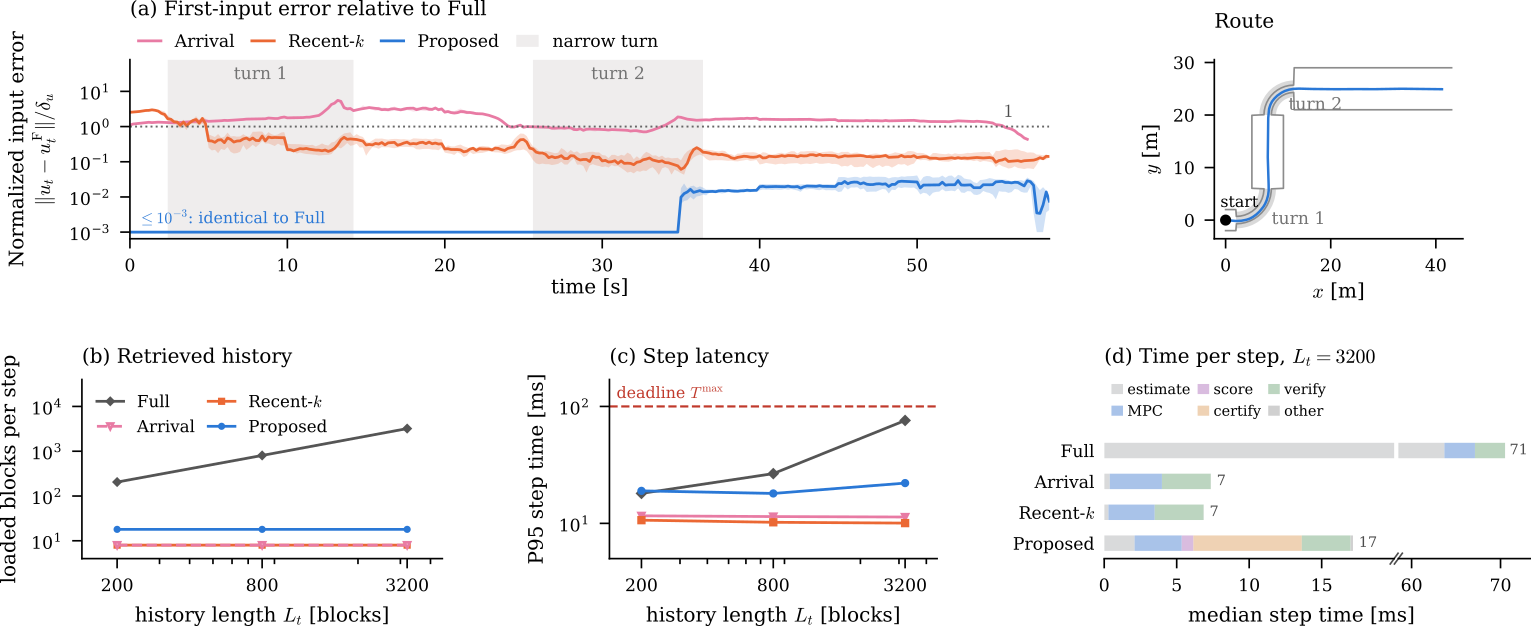}
\caption{Closed-loop ASV results over $10$ paired test seeds. (a) First-input error $\norm{u_t^{\rm exec}-u_t^\full}_2/\delta_{u,t}$ along the route at $L_t=3200$: median (lines) and interquartile range (shading). Gray bands mark the narrow turns, and the dotted line marks an error equal to $\delta_{u,t}$. Errors below $10^{-3}$ are clipped at $10^{-3}$. The right panel shows the channel and a representative \texttt{Proposed} trajectory. (b) Median number of retrieved blocks per step for $L_t\in\{200,800,3200\}$. (c) 95th-percentile step time for $L_t\in\{200,800,3200\}$; the dashed line marks $T_t^{\max}$. (d) Median step-time breakdown at $L_t=3200$. \texttt{Full} is computed offline and shown for reference.}
\label{fig:asv_overview}
\end{figure*}

\par Fig.~\ref{fig:asv_overview}(a) compares the normalized first-input deviations with $\delta_{u,t}=3\,\mathrm{N}$, along the route at $L_t=3200$. \texttt{Proposed} stays close to \texttt{Full}, with median normalized errors below $0.1$. In contrast, the median normalized error of \texttt{Recent-$k$} peaks at $1.7$, while \texttt{Arrival} exceeds the tolerance over most of the route. Figs.~\ref{fig:asv_overview}(b)--(c) show the computation required as the history grows from $200$ to $3200$ blocks. \texttt{Proposed} retrieves an approximately constant number of blocks, and its $95$th-percentile step time remains around $18$--$22$\,ms, whereas that of \texttt{Full} increases from $18.0$ to $75.9$\,ms. Panel~(d) separates the computational stages. Estimation, MPC, and the release test (\emph{verify}) are common to all methods. \texttt{Proposed} additionally constructs and scores cache-derived keys (\emph{score}) and evaluates the posterior geometry and omission certificate (\emph{certify}). It can be seen that certification is the largest component of the step time of \texttt{Proposed} and accounts for most of its overhead relative to the fixed-window baselines.
 
\begin{table}[t]
\caption{ASV Results at $L_t=3200$}
\label{tab:asv_results}
\footnotesize
\setlength{\tabcolsep}{1.2pt}
\begin{tabular}{lccccc}
\toprule
Method & Retrieved & Input & Time & Cost / Full & Backup \\
 & (\%) & error & (ms) & (mean $\pm$ SD) & (\%) \\
\midrule
\texttt{Full} (offline) & $100$ & $0$ & $75.9$ & $1$ & -- \\
\texttt{Arrival} & $0.25$ & $3.46$ & $11.3$ & $1.161 \pm 0.024$ & $0.0$ \\
\texttt{Recent-$k$} & $0.25$ & $1.71$ & $10.1$ & $1.069 \pm 0.020$ & $0.0$ \\
\texttt{Proposed} & $0.56$ & $0.04$ & $22.1$ & $1.000 \pm 0.000$ & $0.2$ \\
\bottomrule
\end{tabular}
\end{table}

\par Table~\ref{tab:asv_results} summarizes the results at $L_t=3200$: the median fraction of retrieved factors, the $95$th percentiles of the normalized input error ($\norm{u_t^{\rm exec}-u_t^\full}_2/\delta_{u,t}$) and step time, the paired closed-loop cost ratio to \texttt{Full}, and the backup frequency. \texttt{Proposed} retrieves a median of $0.56$\% of the blocks and releases a candidate at $99.8$\% of the steps, using the backup at the remaining $0.2$\% where no releasable candidate is obtained before $T_t^{\max}$. Its closed-loop cost matches that of \texttt{Full} to the reported precision ($1.000\pm0.000$), with no observed hard-constraint violation. \texttt{Arrival} and \texttt{Recent-$k$} require less computation but increase the closed-loop cost by $16.1$\% and $6.9$\%, respectively. The larger deviations of \texttt{Arrival} highlight a trade-off: compressing older factors into the quadratic arrival term $\phi_{t,0}$ keeps the estimation problem small, but the fixed term retains invalid contributions and may become inaccurate as the estimate moves away from the Taylor expansion points. In contrast, \texttt{Proposed} excludes the flagged blocks, evaluates selected factors in their original nonlinear form, and bounds the omitted decision influence through the certificate. In exchange, it retains the raw factors together with per-factor caches (anchored gradients, Hessians, etc.), requiring $O(L_t)$ storage, and scores all $L_t$ keys at each step at a cost of $O(L_tn_\eta r)$. However, scoring consists of low-dimensional operations on cached vectors, which are much cheaper than repeatedly evaluating and linearizing all raw factors within the estimator iterations. This helps explain why, as $L_t$ increases from $200$ to $3200$, the measured $95$th-percentile step time of \texttt{Proposed} remains around $18$--$22$\,ms. More importantly, the two approaches can be combined in principle: part of the older history can be compressed into an MHE arrival term $\phi_{t,0}$, while MPC-induced queries select from the remaining raw blocks according to the current control need.

\par The released candidates are further audited offline. Among $2914$ releases passing the decision-sufficiency test \eqref{eq:decision_test}, no violation of the decision-deviation bounds \eqref{eq:uniform_decision_bound} is found. The omission certificate $\bar E_t$ exceeds the realized decision-signature error $e_{\Psi,t}^{\rm act}$ by a median factor of $2.9$, with a minimum of $1.13$. Thus, the certificate bounds hold for all audited cases within the numerical tolerance $\varepsilon_{\rm num}=10^{-3}$. However, this audit compares solutions only on the selected branch ($\cE_t^{\rm cmp}=\varnothing$), not across alternative branches, and therefore does not assess global optimality. Moreover, the constants $\rho_{\SR,t}$ and $L_{\mathcal C,t}$ used in the ASV test are calibrated offline, not derived as mathematically rigorous bounds. Unlike the convex benchmark, where closed-form bounds support a rigorous guarantee relative to the global full-history input, the ASV results provide empirical validation of the selected-branch certificate. Together with the closed-loop results, this audit demonstrates that the certify--expand framework retains full-history decision quality with substantially less computation in this more complex nonlinear case study.
\subsection{Shared-KKT reuse for MPC-RL}
\label{sec:exp_kkt}

\par We finally evaluate the computational benefit of \eqref{eq:shared_kkt} at $100$ released ASV candidates. For each candidate, we compute the policy Jacobian $D_\theta\pi_{\theta_t}$ in two ways: either reusing the KKT factorization already available from the attention computation, or forming a fresh factorization before solving the same sensitivity system. Reuse reduces the mean additional computation time from $0.48$ to $0.052$\,ms, a $9.2$-fold speedup, without loss of accuracy.
\section{Conclusion}
\label{sec:conclusion}
\par This paper introduced a decision-driven history-attention framework for adaptive MPC that prioritizes past observations by their impact on the current control decision, addressing the tension between growing historical records and real-time computational efficiency. Unified by a common MPC-induced geometry, the certify--expand procedure governs both what history to retrieve and when to stop, with rigorous bounds on decision changes under the stated conditions. The convex benchmark demonstrates these analytical guarantees, while the nonlinear ASV case study shows practical scalability over the tested history lengths, recovering full-history closed-loop performance using a median of less than $1$\% of the historical blocks. Furthermore, reusing the underlying KKT factorization supports policy differentiation for MPC-RL with little additional computational overhead. Ultimately, this framework establishes a control-theoretic interpretation of query--key--value attention for MPC history selection, shifting history selection from estimation-centric heuristics to a decision-driven paradigm.


\appendix
\section*{Appendix}

\section{Proof of Lemma~\ref{lem:estimator_error}}
\label{sec:pf_lemma1}

Splitting the full-history gradient into selected and omitted contributions and applying \eqref{eq:estimator_tolerance} and \eqref{eq:grad_validity} at $\widehat\eta_t^\cI$ gives
\begin{equation*}
 \norm{\nabla\Phi_t^\full(\widehat\eta_t^\cI)}_{M_{\eta,t}^{-1}}\leq\mu_t\bar e_{\eta,t}(\cI;R)\leq\mu_tR.
\end{equation*}
We first show that $\eta_t^\full$ lies in the trial ball. Suppose instead that $d:=\norm{\eta_t^\full-\widehat\eta_t^\cI}_{M_{\eta,t}}>R$, and let $v:=(\eta_t^\full-\widehat\eta_t^\cI)/d$. By convexity, the Hessian is positive semidefinite along this segment; by \eqref{eq:full_strong_convexity}, its curvature along $v$ is at least $\mu_t$ for $0\leq s\leq R$. Continuity makes the integral strictly larger than $\mu_tR$ when $d>R$. Stationarity at $\eta_t^\full$ therefore gives
\[
 \begin{aligned}
 \mu_tR &< \int_0^d v\trans\nabla^2\Phi_t^\full(\widehat\eta_t^\cI+sv)v\,ds
          =-v\trans\nabla\Phi_t^\full(\widehat\eta_t^\cI)\\
        &\leq \norm{\nabla\Phi_t^\full(\widehat\eta_t^\cI)}_{M_{\eta,t}^{-1}}
          \leq\mu_tR,
 \end{aligned}
\]
a contradiction. Hence the selected-to-full segment lies in the trial ball. Integrating the local curvature bound along this segment yields
\begin{equation*}
 \mu_t\norm{\zeta_t}_2
 \leq\norm{\nabla\Phi_t^\full(\widehat\eta_t^\cI)}_{M_{\eta,t}^{-1}}
 \leq\mu_t\bar e_{\eta,t}(\cI;R),
\end{equation*}
which proves \eqref{eq:eta_error_result}.
\hfill$\square$
\section{Proof of Lemma~\ref{lem:influence}}
\label{sec:pf_lemma2}

By \cref{lem:estimator_error} and the self-consistency condition, $\eta_t^\full$ lies in $\cB_t(\widehat\eta_t^\cI,R)$. Since this ball is convex, it contains the entire selected-to-full segment. Define its average whitened curvature by $\overline B_t:= \int_0^1 H_t^{\rm w} \bigl(\widehat\eta_t^\cI+sM_{\eta,t}^{-1/2}\zeta_t\bigr)\,ds$. The local curvature bound~\eqref{eq:full_strong_convexity} and envelope~\eqref{eq:curvature_envelope} imply $\overline B_t\succeq\mu_tI$ and $\norm{\overline B_t-B_t^{\rm ref}}_2\leq\delta_{H,t}(R)$. The inverse identity
\[
  \overline B_t^{-1}-(B_t^{\rm ref})^{-1}
  =\overline B_t^{-1}(B_t^{\rm ref}-\overline B_t)
  (B_t^{\rm ref})^{-1}
\]
thus bounds its norm by $\delta_{H,t}(R)/(\mu_t\mu_t^{\rm ref})$.

Stationarity at $\eta_t^\full$ and integration of the full-history Hessian along the segment yield
\[
\zeta_t
=
-\overline B_t^{-1}M_{\eta,t}^{-1/2}
\nabla\Phi_t^\full(\widehat\eta_t^\cI).
\]
Decomposing this gradient into the selected and omitted factor contributions and subtracting $\widetilde\zeta_t$, we apply the preceding inverse bound, the gradient envelopes, and the selected-solve tolerance~\eqref{eq:estimator_tolerance} to obtain
\begin{align*}
  \norm{\zeta_t-\widetilde\zeta_t}_2
  &\leq
  \frac{\varepsilon_{{\rm opt},t}}{\mu_t}
  +\frac{1}{\mu_t}\sum_{j\notin\cI}\delta_{d,t,j}(R)\\
  &+
  \frac{\delta_{H,t}(R)}{\mu_t\mu_t^{\rm ref}}
  \sum_{j\notin\cI}
  \norm{\widetilde d_{t,j}(\widehat\eta_t^\cI)}_{M_{\eta,t}^{-1}}=\varepsilon_{{\rm rem},t}(\cI;R),
\end{align*}
which proves \eqref{eq:influence_decomposition}.
\hfill$\square$

\bibliographystyle{unsrt}        
\bibliography{autosam.bib}           

@article{kulhavy1993forgetting,
  author  = {Kulhav{\'y}, Rudolf and Zarrop, Martin B.},
  title   = {On a general concept of forgetting},
  journal = {International Journal of Control},
  volume  = {58},
  number  = {4},
  pages   = {905--924},
  year    = {1993},
  doi     = {10.1080/00207179308923034}
}

@article{lorenzen2019robust,
  author  = {Lorenzen, Matthias and Cannon, Mark and Allg{\"o}wer, Frank},
  title   = {Robust {MPC} with recursive model update},
  journal = {Automatica},
  volume  = {103},
  pages   = {461--471},
  year    = {2019},
  doi     = {10.1016/j.automatica.2019.02.023}
}

@article{heirung2017dual,
  author  = {Heirung, Tor Aksel N. and Ydstie, B. Erik and Foss, Bjarne},
  title   = {Dual adaptive model predictive control},
  journal = {Automatica},
  volume  = {80},
  pages   = {340--348},
  year    = {2017},
  doi     = {10.1016/j.automatica.2017.01.030}
}

@article{zavala2009advanced,
  author  = {Zavala, Victor M. and Biegler, Lorenz T.},
  title   = {The advanced-step {NMPC} controller: Optimality, stability and robustness},
  journal = {Automatica},
  volume  = {45},
  number  = {1},
  pages   = {86--93},
  year    = {2009},
  doi     = {10.1016/j.automatica.2008.06.011}
}

@article{jost2015online,
  author  = {Jost, Michael and Pannocchia, Gabriele and M{\"o}nnigmann, Martin},
  title   = {Online constraint removal: Accelerating {MPC} with a {L}yapunov function},
  journal = {Automatica},
  volume  = {57},
  pages   = {164--169},
  year    = {2015}
}

@article{naf2025choose,
  author  = {N{\"a}f, Joshua and Moffat, Keith and Eising, Jaap and D{\"o}rfler, Florian},
  title   = {Choose Wisely: Data-driven Predictive Control for Nonlinear Systems Using Online Data Selection},
  journal = {arXiv preprint arXiv:2503.18845},
  year    = {2025}
}

@article{beerwerth2025less,
  author  = {Beerwerth, Julius and Alrifaee, Bassam},
  title   = {Less is More: Contextual Sampling for Nonlinear Data-Driven Predictive Control},
  journal = {arXiv preprint arXiv:2503.23890},
  year    = {2025}
}

@article{li2025datamodel,
  author  = {Li, Jiachen and Li, Shihao and Xu, Jiamin and Bakshi, Soovadeep and Chen, Dongmei},
  title   = {Datamodel-Based Data Selection for Nonlinear Data-Enabled Predictive Control},
  journal = {arXiv preprint arXiv:2512.00276},
  year    = {2025}
}

@article{li2025rds,
  author  = {Li, Jiachen and Li, Shihao and Chu, Jian and Chen, Dongmei},
  title   = {{RDS-DeePC}: Robust Data Selection for Data-Enabled Predictive Control via Sensitivity Score},
  journal = {arXiv preprint arXiv:2511.22952},
  year    = {2025}
}

@inproceedings{vaswani2017attention,
  author    = {Ashish Vaswani and Noam Shazeer and Niki Parmar and Jakob Uszkoreit and Llion Jones and Aidan N. Gomez and {\L}ukasz Kaiser and Illia Polosukhin},
  title     = {Attention Is All You Need},
  booktitle = {Advances in Neural Information Processing Systems},
  volume    = {30},
  pages     = {5998--6008},
  year      = {2017},
  url       = {https://proceedings.neurips.cc/paper/7181-attention-is-all-you-need}
}

@article{gros2020datadriven,
  title={Data-driven economic {NMPC} using reinforcement learning},
  author={Gros, S{\'e}bastien and Zanon, Mario},
  journal={IEEE Transactions on Automatic Control},
  volume={65},
  number={2},
  pages={636--648},
  year={2019},
  publisher={IEEE}
}

@inproceedings{amos2018differentiable,
 author = {Amos, Brandon and Jimenez, Ivan and Sacks, Jacob and Boots, Byron and Kolter, J. Zico},
 booktitle = {Advances in Neural Information Processing Systems},
 pages = {},
 publisher = {Curran Associates, Inc.},
 title = {Differentiable {MPC} for End-to-End Planning and Control},
 volume = {31},
 year = {2018}
}

@inproceedings{amos2017optnet,
  author    = {Amos, Brandon and Kolter, J Zico},
  title     = {{OptNet}: Differentiable Optimization as a Layer in Neural Networks},
  booktitle = {Proceedings of the 34th International Conference on Machine Learning},
  series    = {Proceedings of Machine Learning Research},
  volume    = {70},
  pages     = {136--145},
  year      = {2017},
  publisher = {PMLR},
}

@inproceedings{xiao2023performermpc,
  author    = {Xiao, Xuesu and Zhang, Tingnan and Choromanski, Krzysztof and Lee, Edward and Francis, Anthony and others},
  title     = {Learning Model Predictive Controllers with Real-Time Attention for Real-World Navigation},
  booktitle = {Proceedings of the 6th Conference on Robot Learning},
  volume    = {205},
  pages     = {1708--1721},
  year      = {2023},
  publisher = {PMLR},
}

@article{subramanian2022ais,
  title={Approximate information state for approximate planning and reinforcement learning in partially observed systems},
  author={Subramanian, Jayakumar and Sinha, Amit and Seraj, Raihan and Mahajan, Aditya},
  journal={Journal of Machine Learning Research},
  volume={23},
  number={12},
  pages={1--83},
  year={2022}
}

@article{rao2003mhe,
  author  = {Christopher V. Rao and James B. Rawlings and David Q. Mayne},
  title   = {Constrained State Estimation for Nonlinear Discrete-Time Systems: Stability and Moving Horizon Approximations},
  journal = {IEEE Transactions on Automatic Control},
  volume  = {48},
  number  = {2},
  pages   = {246--258},
  month   = feb,
  year    = {2003},
  doi     = {10.1109/TAC.2002.808470}
}

@article{alessandri2008mhe,
  author  = {Angelo Alessandri and Marco Baglietto and Giorgio Battistelli},
  title   = {Moving-Horizon State Estimation for Nonlinear Discrete-Time Systems: New Stability Results and Approximation Schemes},
  journal = {Automatica},
  volume  = {44},
  number  = {7},
  pages   = {1753--1765},
  year    = {2008},
  doi     = {10.1016/j.automatica.2007.11.020}
}

@article{robinson1980strong,
  title={Strongly regular generalized equations},
  author={Robinson, Stephen M},
  journal={Mathematics of Operations Research},
  volume={5},
  number={1},
  pages={43--62},
  year={1980},
  publisher={INFORMS}
}

@book{fiacco1983sensitivity,
  author    = {Anthony V. Fiacco},
  title     = {Introduction to Sensitivity and Stability Analysis in Nonlinear Programming},
  series    = {Mathematics in Science and Engineering},
  volume    = {165},
  publisher = {Academic Press},
  year      = {1983},
  isbn      = {9780122544507}
}

@book{bonnans2000perturbation,
  author    = {J. Fr{\'e}d{\'e}ric Bonnans and Alexander Shapiro},
  title     = {Perturbation Analysis of Optimization Problems},
  publisher = {Springer},
  address   = {New York},
  year      = {2000},
  doi       = {10.1007/978-1-4612-1394-9}
}

@article{eckart1936lowrank,
  author  = {Carl Eckart and Gale Young},
  title   = {The Approximation of One Matrix by Another of Lower Rank},
  journal = {Psychometrika},
  volume  = {1},
  number  = {3},
  pages   = {211--218},
  year    = {1936},
  doi     = {10.1007/BF02288367}
}

@article{mayne2000mpc,
  author  = {David Q. Mayne and James B. Rawlings and Christopher V. Rao and Pierre O. M. Scokaert},
  title   = {Constrained Model Predictive Control: Stability and Optimality},
  journal = {Automatica},
  volume  = {36},
  number  = {6},
  pages   = {789--814},
  year    = {2000},
  doi     = {10.1016/S0005-1098(99)00214-9}
}

@book{rawlings2024mpc,
  title={Model Predictive Control: Theory, Computation, and Design},
  author={Rawlings, J.B. and Mayne, D.Q. and Diehl, M.},
  isbn={9780975937730},
  year={2017},
  publisher={Nob Hill Publishing}
}

@article{kaess2012isam2,
  title={iSAM2: Incremental smoothing and mapping using the Bayes tree},
  author={Kaess, Michael and Johannsson, Hordur and Roberts, Richard and Ila, Viorela and Leonard, John J and Dellaert, Frank},
  journal={The International Journal of Robotics Research},
  volume={31},
  number={2},
  pages={216--235},
  year={2012},
  publisher={Sage Publications Sage UK: London, England}
}

@article{dave2024ais,
  title={Approximate information states for worst case control and learning in uncertain systems},
  author={Dave, Aditya and S., Nishanth Venkatesh and Malikopoulos, Andreas A.},
  journal={IEEE Transactions on Automatic Control},
  volume={70},
  number={1},
  pages={127--142},
  year={2025},
  publisher={IEEE}
}

@article{celestini2024transformermpc,
  title={Transformer-based model predictive control: Trajectory optimization via sequence modeling},
  author={Celestini, Davide and Gammelli, Daniele and Guffanti, Tommaso and D'Amico, Simone and Capello, Elisa and Pavone, Marco},
  journal={IEEE Robotics and Automation Letters},
  volume={9},
  number={11},
  pages={9820--9827},
  year={2024},
  publisher={IEEE}
}

@article{elmachtoub2022smart,
  title={Smart `Predict, Then Optimize''},
  author={Elmachtoub, Adam N and Grigas, Paul},
  journal={Management science},
  volume={68},
  number={1},
  pages={9--26},
  year={2022},
  publisher={INFORMS}
}

@article{nouwens2023constraintadaptive,
  title={Constraint-Adaptive {MPC} for Linear Systems: A System-Theoretic Framework for Speeding up {MPC} Through Online Constraint Removal},
  author={Nouwens, Sven Adrianus Nicolaas and Paulides, Margarethus Marius and Heemels, Maurice},
  journal={Automatica},
  volume={157},
  pages={111243},
  year={2023},
  publisher={Elsevier}
}

@article{kim2026shield,
  title={{SHIELD}: Scalable Optimal Control with Certification Using Duality and Convexity},
  author={Kim, Hansung and Nair, Siddharth H and Borrelli, Francesco},
  journal={arXiv preprint arXiv:2605.09171},
  year={2026}
}

@article{subotic2022sensitivity,
  title={Quantitative sensitivity bounds for nonlinear programming and time-varying optimization},
  author={Suboti{\'c}, Irina and Hauswirth, Adrian and D{\"o}rfler, Florian},
  journal={IEEE Transactions on Automatic Control},
  volume={67},
  number={6},
  pages={2829--2842},
  year={2021},
  publisher={IEEE}
}

@article{bemporad2002explicit,
  title={The explicit linear quadratic regulator for constrained systems},
  author={Bemporad, Alberto and Morari, Manfred and Dua, Vivek and Pistikopoulos, Efstratios N},
  journal={Automatica},
  volume={38},
  number={1},
  pages={3--20},
  year={2002},
  publisher={Elsevier}
}

@article{tondel2003algorithm,
  title={An algorithm for multi-parametric quadratic programming and explicit {MPC} solutions},
  author={T{\o}ndel, Petter and Johansen, Tor Arne and Bemporad, Alberto},
  journal={Automatica},
  volume={39},
  number={3},
  pages={489--497},
  year={2003},
  publisher={Elsevier}
}

@inproceedings{cai2026cost,
  title={Cost-Matching Model Predictive Control for Efficient Reinforcement Learning in Humanoid Locomotion},
  author={Cai, Wenqi and Vamvoudakis, Kyriakos G. and Gros, S{\'e}bastien and Tzes, Anthony},
  booktitle={2026 65th IEEE Conference on Decision and Control (CDC)},
  year={2026},
  organization={IEEE},
  note={In press. An earlier version is available as arXiv:2603.28243}
}

@inproceedings{zinage2024transformermpc,
  title={{TransformerMPC}: Accelerating model predictive control via transformers},
  author={Zinage, Vrushabh and Khalil, Ahmed and Bakolas, Efstathios},
  booktitle={2025 IEEE International Conference on Robotics and Automation (ICRA)},
  pages={9221--9227},
  year={2025},
  organization={IEEE}
}

@article{chen2026transformerencoder,
  title={Successive convex optimization for transformer encoder model predictive control},
  author={Chen, Xingxiao and Cannon, Mark},
  journal={arXiv preprint arXiv:2605.14846},
  year={2026}
}

@article{marino2026stac,
  title={Stable Transformer-Actor-Critic Model Predictive Control: A Contraction Analysis Approach},
  author={Marino, Antonio and Modugno, Valerio and Cognetti, Marco},
  journal={arXiv preprint arXiv:2606.20197},
  year={2026}
}

@article{lee2026pear,
  title={Decision-Focused Learning via Tangent-Space Projection of Prediction Error},
  author={Lee, Junhyeong and Jin, Sangjin and Lee, Yongjae},
  journal={arXiv preprint arXiv:2605.01361},
  year={2026}
}

@inproceedings{tzachristas2025topk,
  title={A Mathematical Theory of Top-$k$ Sparse Attention via Total Variation Distance},
  author={Tzachristas, Georgios and Deng, Lei and Tzachristas, Ioannis and Zhang, Gong and Chen, Renhai},
  booktitle={2026 IEEE International Symposium on Information Theory (ISIT)},
  pages={1--6},
  year={2026},
  organization={IEEE}
}

@article{alessandri2025robust,
  title={Robust moving horizon estimation for nonlinear systems: From perfect to imperfect optimization},
  author={Alessandri, Angelo},
  journal={Automatica},
  volume={175},
  pages={112187},
  year={2025},
  publisher={Elsevier}
}

@article{schiller2026nonlinear,
  title={Nonlinear moving horizon estimation for robust state and parameter estimation},
  author={Schiller, Julian D and M{\"u}ller, Matthias A},
  journal={Automatica},
  volume={185},
  pages={112790},
  year={2026},
  publisher={Elsevier}
}

@article{cai2023energy,
  title={Energy management in residential microgrid using model predictive control-based reinforcement learning and Shapley value},
  author={Cai, Wenqi and Kordabad, Arash Bahari and Gros, S{\'e}bastien},
  journal={Engineering Applications of Artificial Intelligence},
  volume={119},
  pages={105793},
  year={2023},
  publisher={Elsevier}
}

@inproceedings{barron2019general,
  title={A general and adaptive robust loss function},
  author={Barron, Jonathan T},
  booktitle={2019 IEEE/CVF Conference on Computer Vision and Pattern Recognition (CVPR)},
  pages={4326--4334},
  year={2019},
  organization={IEEE}
}
\end{document}